%% file: main.tex
\documentclass[aps,prl,twocolumn,superscriptaddress,amsmath,amssymb,longbibliography,nobibnotes]{revtex4-2}

\usepackage{booktabs}
\usepackage{graphicx}
\usepackage{bibunits}
\usepackage{hyperref}
\usepackage{xcolor}
\usepackage{multirow}

\DeclareMathOperator*{\argmin}{arg\,min}

\makeatletter
\newcommand{\apptocfile}{atoc}

\newcommand{\setupSM}{%
  \clearpage
  \onecolumngrid

  \setcounter{page}{1}
  \renewcommand{\thepage}{S\arabic{page}}

  \setcounter{figure}{0}
  \renewcommand{\thefigure}{S\arabic{figure}}
  \setcounter{table}{0}
  \renewcommand{\thetable}{S\arabic{table}}

  \setcounter{secnumdepth}{2}
  \setcounter{section}{0}
  \setcounter{subsection}{0}
  \renewcommand{\thesection}{\Alph{section}}
  \renewcommand{\thesubsection}{\Alph{section}.\arabic{subsection}}

  \renewcommand{\p@subsection}{}
  \renewcommand{\p@subsubsection}{}

  \numberwithin{equation}{section}
  \renewcommand{\theequation}{\Alph{section}\arabic{equation}}

  \let\apptoc@orig@addtocontents\addtocontents
  \long\def\addtocontents##1##2{%
    \def\apptoc@ext{##1}%
    \def\apptoc@toc{toc}%
    \ifx\apptoc@ext\apptoc@toc
      \apptoc@orig@addtocontents{\apptocfile}{##2}%
    \else
      \apptoc@orig@addtocontents{##1}{##2}%
    \fi
  }%
}
\newcommand{\appendixtableofcontents}{%
  \vspace{2em}
  \begin{center}
    \textbf{\MakeUppercase{Supplementary Materials}}
  \end{center}
  \vspace{1em}

  \@starttoc{\apptocfile}

  \vspace{1em}
  \hrule
  \vspace{2em}
}
\makeatother

\hypersetup{
    colorlinks=true,
    linkcolor=blue,
    filecolor=magenta,
    urlcolor=blue,
    citecolor=blue,
}

\newcommand{\uz}{{u_0^{(0)}}}
\newcommand{\vz}{{v_0^{(0)}}}
\newcommand{\Udd}{U_{dd}}
\newcommand{\E}{\mathrm{E}}

\begin{document}

\title{Energy--reliability tradeoffs at the limits of CMOS voltage scaling}

\author{Trevor McCourt}
\email{tmccourt@mit.edu}
\affiliation{Department of Electrical Engineering and Computer Science, MIT}

\author{Ila R. Fiete}
\affiliation{Department of Brain and Cognitive Sciences, McGovern Institute, MIT}

\author{Isaac L. Chuang}
\affiliation{Department of Electrical Engineering and Computer Science, MIT}
\affiliation{Department of Physics, MIT}
\date{\today}
\begin{abstract}
AI models may be able to efficiently correct for the errors introduced by ultra-low-voltage, \emph{reliably unreliable} digital processors: this work develops a complete physical theory of the \emph{energy-reliability tradeoffs} inherent to this new type of hardware, opening the door to system design. Our analysis shows that a CMOS multiply-accumulate circuit could operate efficiently at voltages as low as $\sim 120$\, mV, using $\sim 40\times$ less energy per operation than a standard 1\, V implementation, while maintaining error rates low enough to run inference on a fault-tolerant AI model. Errors in other critical circuits, such as communication interconnects, are governed by the same physics as the logic that we focus on here. As such, it should be straightforward to extend our theory to cover most aspects of a modern AI inference processor: useful, reliably unreliable hardware may not be too far out of reach.
\end{abstract}

\maketitle

\begin{bibunit}[apsrev4-2]

\nocite{apsrev42Control}

\input{main_content}

\putbib[references]

\end{bibunit}

\setupSM

\appendixtableofcontents

\begin{bibunit}[apsrev4-2]

\nocite{apsrev42Control}

\input{appendix_content}

\end{bibunit}

\end{document}

%% file: main_content.tex
With very few exceptions, the current practice of computer engineering mandates that hardware logic circuits be perfectly reliable \cite{ernst2003razor, heath1998defect}. Existing algorithms are largely not designed to correct or even detect errors; today, the impact of a single erroneously flipped bit in a large digital computation is often catastrophic \cite{hochschild2021cores, mukherjee2003systematic}.

This requirement of absolute reliability is in direct conflict with the most straightforward way to make computers more energy efficient: voltage swing reduction \cite{chandrakasan1992low}. Digital computers differentiate $1$ from $0$ by a voltage difference $V_{dd}$; the energy required to charge a wire and move a bit of information around a chip scales with $V_{dd}^2$. At the same time, as voltages are reduced, the current-carrying properties of the individual transistors that make up digital logic gates become more sensitive to random manufacturing process variations. In the limit of very low voltages (in the \emph{subthreshold} regime), the current conducted by NMOS and PMOS transistors $I_{n/p}$ becomes exponentially sensitive to variation \cite{vittoz2003cmos},
\begin{equation}\label{eq:current}
    I_{n/p} \propto e^{-V^{(n/p)}_{th}/V_T}
\end{equation}
$V_{th}$ is the transistor's threshold voltage, which is famously normally distributed due to process variations \cite{pelgrom1989matching},
\begin{equation}\label{eq:thresh_var}
    -\frac{V^{(n/p)}_{th}}{V_T} \sim \mathcal{N} \left( \mu_{n/p}, \sigma^2\right)
\end{equation}
$V_T$ is the thermal voltage that sets the maximum sensitivity of transistors to changes to the voltages applied to their terminals,
\begin{equation}\label{eq:thermal_voltage}
    V_T = \frac{k_B T}{e}
\end{equation}
where $T$ is the temperature local to the transistor, $k_B$ is Boltzmann's constant, and $e$ is the electron charge.

\begin{figure}
 \centering
 \includegraphics[width=\linewidth]{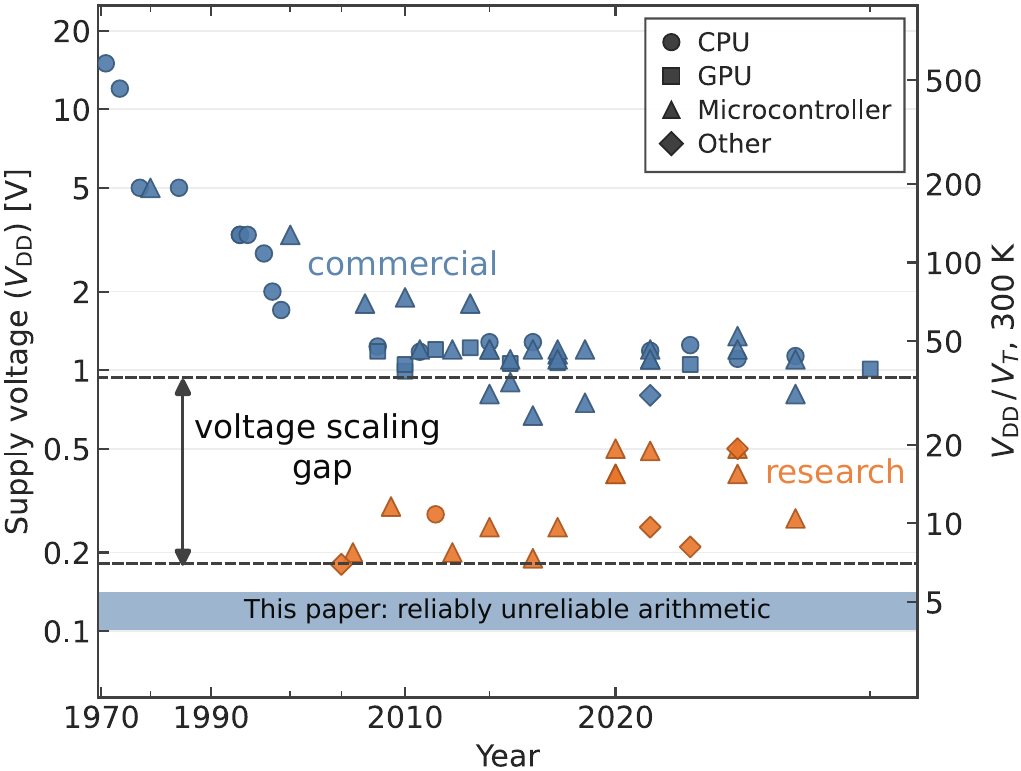}
 \caption{\textbf{The voltage scaling gap.} This paper proposes that, by relaxing strict hardware reliability constraints via fault-tolerant algorithm design, it may become possible to build commercial processors that reach and potentially even exceed the limits of voltage scaling identified in research \cite{wang2005180,zhai20062,hanson2008exploring,kwong200865,jain2012280mv,lutkemeier201265,myers20158,reyserhove2017differential,uytterhoeven2018sub,hoang2020low,hiienkari20200,prabhat202027,uytterhoeven2021design,schiavone2021arnold,li2022tica,conti2023marsellus,bauer2023risc,yu2023negative,nguyen2024risc}. Existing commercial processors (blue) run at voltage levels far above what has been demonstrated in the lab because production chips need to be highly reliable. The voltage scaling gap is the space in between; as the energy use of AI continues to skyrocket, crossing it becomes ever more important.}
 \label{fig:scaling_gap}
\end{figure}

\begin{figure*}
 \centering
 \includegraphics[width=\linewidth]{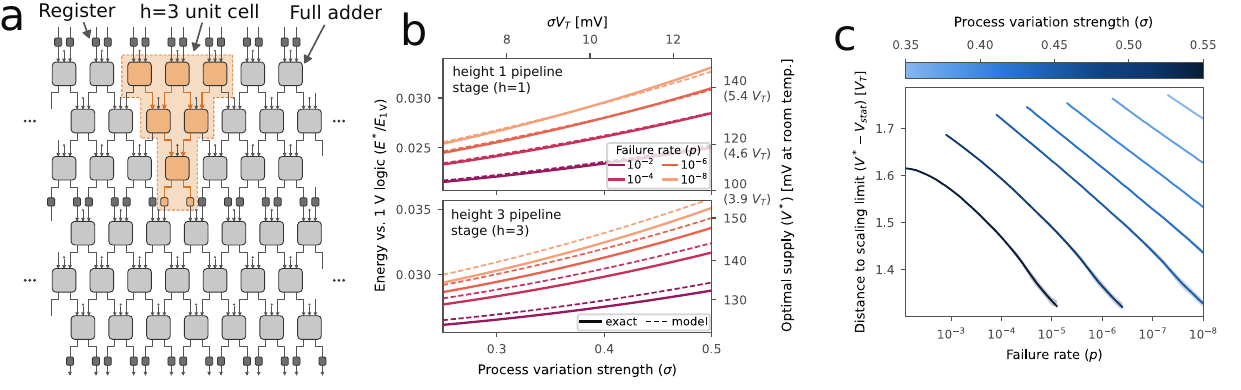}
 \caption{\textbf{Energy-reliability tradeoffs in CMOS arithmetic circuits near voltage scaling limits. (a)} The topology of the bulk of a pipelined carry-save array multiplier. An array of full-adders (large squares) processes partial products (hanging input to each full-adder) into the result of a MAC operation. The array can be pipelined by inserting registers (small squares) after every $h$ rows ($h=3$ shown here). The unit cell of the pipelined circuit is an inverted pyramid of full adders with height $h$.  \textbf{(b)} The optimal operating point of the multiplier pipeline stage vs allowable error rate, and process variation strength. The top and bottom panel show results for $h=1$ and $h=3$ pipeline stages, respectively. The solid lines show exact values obtained via large-scale monte-carlo simulation. The dashed lines show the predictions of our theoretical model (Eq.~\ref{eq:energy_reliability}). \textbf{(c)} The distance between the optimal operating point and the floor imposed by static failure. As shown for the $h=3$ pipeline stage, $V^*$ is only $1-2 V_T$ in excess of $V_{\text{stat}}$, which is the voltage at which the entire error budget is consumed by static failure. Reliably-unreliable logic can operate near the ultimate limits of voltage scaling.}
 \label{fig:energy_fig}
\end{figure*}

Consequently, as voltages are lowered, faulty logic becomes increasingly likely to introduce \emph{dynamic} and \emph{static} errors into computations. Dynamic errors \cite{hitchcock1988timing, agarwal2003statistical} arise when random process variation leaves a logic block with one or more very weak transistors, slowing propagation from its inputs to its outputs so much that the correct result does not arrive before the next clock edge. Static errors \cite{mccourt2026reliable, swanson1972ion} arise when a logic block becomes so severely imbalanced by process variation that it always outputs the wrong answer, regardless of timing.

As shown in Fig.~\ref{fig:scaling_gap}, the unreliability that naturally follows from low-voltage operation has created a \emph{voltage scaling gap} between energy-efficient computing technology in research and production. The absolute limits of voltage scaling were established by groundbreaking experimental work in the early 2000s, which showed that, in controlled laboratory conditions, digital logic could be made to function at voltages as low as $\sim 180 \text{mV}$ \cite{hanson2008exploring, wang2005180,zhai20062}. These low-voltage chips were the first to operate at the energy-\emph{optimal} voltage, which balances the contributions of leakage (the current that flows through transistors in their nominally ``off '' state) and charging to a processor's overall energy budget \cite{calhoun_orig, calhoun2005modeling}. Unfortunately, this technology has not yet seen practical application because production chips must be extremely reliable: even a single failure per week or per month is generally unacceptable. As a result, most commercial processors still operate at voltages near $V_{dd} = 1 \text{V}$.

However, recent research has shown that digital hardware for neural network inference may not need to be perfectly reliable after all \cite{mccourt2026fault}. When trained on the same distribution of hardware faults seen at inference time, LLMs seem to learn to compute within ``good '' error-correcting codes that consume a finite, small fraction of the model's total computational capacity at any scale. Concretely, in experiments involving $\sim 1 \text{B}$-parameter LLMs, an error-correction overhead of $\sim 20\%$ was observed for a model running on hardware that corrupted the results of $\sim 1\%$ of all underlying multiply-accumulate (MAC) operations.

The apparent fault tolerance of AI models opens up a tantalizing possibility for near-term, energy-efficient AI hardware: digital, \emph{reliably unreliable} processors in which most critical circuitry operates on leakage-limited voltage swings. In such a processor, arithmetic and communication circuitry are explicitly operated in a regime where errors are occasionally introduced into computations, gaining efficiency as the error rate increases. Software running on a reliably-unreliable processor must be designed (or trained) to correct these occasional faults, maintaining robustness at the system level despite hardware flakiness.

Before reliably unreliable processors can be designed, a new theory of \emph{energy-reliability tradeoffs} in CMOS circuits must be developed: the efficiency gained by allowing errors into computations needs to be weighed against the overhead of correcting them. If the energy spent correcting errors in software exceeds, or is even comparable to, the energy saved by unreliable hardware, then designing a radically new type of processor is not a worthwhile endeavor. A careful account of all the savings and overheads associated with this new type of AI system is needed.

While studies of reliability have been central to integrated circuit design since its inception \cite{murphy1964cost, stapper1983integrated}, an explicit physical model of how the energy consumption of low-voltage circuitry depends on its allowable error rate has remained elusive. Developing such a model is technically demanding. For example, in logic, errors are controlled by the far tail of a circuit's delay distribution, which must be derived from the differential equations that govern the circuit's dynamics. These equations are highly nonlinear, and randomness enters through independent variations in the parameters of each constituent transistor, which can number thousands even in a simple circuit like a multiplier.

In this work, we develop a complete physical theory of energy-reliability tradeoffs in low-voltage CMOS logic operating in the frequent failure regime, where process-variation-induced (Eq.~\ref{eq:thresh_var}) errors are relatively common. The primary product of this theory is a simple formula that connects the energy consumption of a low-voltage logic circuit to its allowable error rate $p$ and the strength of process variations $\sigma$,
\begin{equation}\label{eq:energy_reliability}
 \frac{E^*}{E_{\text{ref}}} \approx 2 \left( \frac{V_0 + V_{\Delta}}{V_{\text{ref}}}\right)^2
\end{equation}
$E_{\text{ref}}$ is the energy consumption of the same circuit operated at$V_{dd} = V_{\text{ref}}$, where $V_{\text{ref}}$ is chosen to be large enough to make leakage contributions negligible. $V_0$ is a ``geometric '' voltage scale that depends on the circuit's geometry, while $V_{\Delta}$ is a function of $p$ and $\sigma$, and quantifies the coupling between reliability and energy consumption. Simple closed-form expressions exist for both terms, as we present shortly.

Following the lead of the foundational works on low-voltage digital logic, $E^*$ in Eq.~\ref{eq:energy_reliability} is the energy consumed by the circuit at its optimal operating point that balances leakage and charging: $V^*$ is the corresponding optimal operating voltage. Our work extends optimal operating point theory to explicitly include the allowable arithmetic error rate $p$ and the strength of process variations $\sigma$, which enter through the clock period: lower error rates demand longer clock periods, during which more energy leaks away.

Our analysis shows that a pipelined carry-save MAC (Fig.~\ref{fig:energy_fig} (a)) can operate efficiently at voltages as low as $\sim 120 \text{mV}$, using $\sim 40 \times$ less energy than conventional $1 \text{V}$ implementations, while maintaining error rates low enough to run AI inference. This result is summarized in Fig.~\ref{fig:energy_fig} (b), which compares the prediction of Eq.~\ref{eq:energy_reliability} to exact values obtained from extensive Monte Carlo simulations. For a MAC with $N$ bits of precision, the per-MAC error rate will be $\sim N^2/h$ times larger than $p$. As such, according to our experiments, $p \approx 10^{-4}$ is a reasonable error rate target for large-language model inference applications \cite{mccourt2026fault}.

Fig.~\ref{fig:energy_fig} (c) shows that reliably-unreliable MAC circuits operate near the ultimate limits of CMOS voltage scaling, which are set by the onset of frequent static failure \cite{mccourt2026reliable}. At the optimal operating points indicated in Fig.~\ref{fig:energy_fig} (b), we found that circuit failure is predominantly dynamic: almost all logical errors occur because the delay through the pipeline stage exceeds the clock period. However, $V_{\text{stat}}$, the value of $V_{dd}$ at which the failure budget is completely consumed by static failure ($p = p_{\text{stat}}$), lies only $1$--$2\, V_T$ below $V^*$. Reliably-unreliable arithmetic circuitry therefore sits at the efficiency frontier of digital CMOS technology.

The geometric voltage scale $V_{0}$ quantifies the effect of a circuit's maximum critical path length $\ell$ and typical activity patterns on the balance between leakage and charging,
\begin{equation}
    \exp{\frac{V_0}{V_T}} \propto \frac{\ell}{\rho}
\end{equation}
$\ell$ is the depth of the circuit: the number of logic gates on its longest \emph{critical path}, a concept we elaborate on below. $V_0$ grows with $\ell$ because deeper circuits require longer clock periods, increasing leakage energy. $\rho$ measures a circuit's dynamic activity: the average fraction of its logic gates that switch their output from 0 to 1 in response to a new set of inputs. $V_0$ decreases with $\rho$ because more gates switching shifts the balance back towards charging.

$V_{\Delta}$, the voltage scale associated with reliability, quantifies the effect of variations on the leakage-charging balance,
\begin{equation}
    \frac{V_{\Delta}}{V_T} = \sigma^2 + \ln{\left( 1 + \xi \right)}
\end{equation}
The $\sigma^2$ term arises because process variations make transistors both leakier and slower on average. $\xi$ quantifies how far the clock period must be pushed above the mean delay time of a circuit to achieve a particular failure rate,
\begin{equation}\label{eq:clock_excess}
    \begin{gathered}
        \xi \propto \sqrt{\sigma^2 + \sigma_{in}^2}\;\frac{z}{\sqrt{\ell}}\left(1 + \frac{\eta}{\sqrt{\ell}}\, z\right)\\
        z = \Phi^{-1} \left( 1 - \frac{p}{\pi_{\ell}}\right)
    \end{gathered}
\end{equation}
where $\Phi \left( \cdot \right)$ is the standard Gaussian CDF, and $\pi_{\ell}$ is the probability, over different possible input sets to a logic circuit, that the longest possible critical path of length $\ell$ is exercised. $\sigma_{in}$ and $\eta$ are order-1 constants that capture the effects of circuit structure and of the long tail of transistor variability, respectively; both are discussed in more detail later in this manuscript and in SM Sec.~\ref{sec:sm_cumulants}.

These results are extremely encouraging for reliably unreliable processor design because the same physical mechanisms that drive failure in logic also appear in interconnect circuits, which account for most of the energy consumption of existing AI chips. As such, it is reasonable to expect that by slightly extending the theory developed here, a relation similar to Eq.~\ref{eq:energy_reliability} could be developed for interconnect, predicting similar energy savings to what is shown in Fig.~\ref{fig:energy_fig} (b).

Eq.~\ref{eq:energy_reliability} accurately models logic energy-reliability tradeoffs in the ``frequent failure '' regime, where $p$ is relatively large, and circuit failures are predominantly dynamic. It breaks down quickly beyond this regime, where other phenomena like static failures \cite{mccourt2026reliable} and near-static failures (discussed later in this manuscript) start to become relevant.

As one considers smaller and smaller error rates, increasingly exotic failure processes come into play. Phenomena like cosmic rays \cite{ziegler1979effect, baumann2005radiation} and extreme process variation events beyond Eq.~\ref{eq:thresh_var} \cite{murphy1964cost, stapper1983integrated} all become important at the error rates needed to build a reliable conventional processor. It would be impossible to build a simple, interpretable model like Eq.~\ref{eq:energy_reliability} that captures the effects of all such rare events.

Despite the complexity of modeling rare failure events, the empirical data is unambiguous about what it takes to mitigate them: processors reliable enough to run fragile algorithms in production must operate at $V_{dd} \sim 1\,\text{V}$. This is why normalizing Eq.~\ref{eq:energy_reliability} against $E_{\text{ref}}$, the energy of a conventional circuit operating at $V_{\text{ref}} \approx 1\,\text{V}$, is meaningful. While it may be tempting to estimate the ``cost '' of perfect reliability by evaluating Eq.~\ref{eq:energy_reliability} at a tiny value of $p$ (say $10^{-20}$), this lies far outside the range in which Eq.~\ref{eq:energy_reliability} is valid.

Interestingly, Eq.~\ref{eq:energy_reliability} implies an optimal spatial scale for a logic circuit that minimizes its energy consumption. $E^*$ is proportionate to $C$, the capacitance scale associated with a circuit, which generally shrinks as it is made smaller. Conversely, $\sigma$ tends to grow as circuit dimensions shrink because process variations are less suppressed by spatial averaging. The scaling of $C$ and $\sigma^2$ with a circuit's length scale $L$ are therefore in competition, implying the existence of an optimum value of $L$, $L^*$. In the Dennard scaling era, the simple scalings $C \propto L$ and $\sigma \propto 1/L$ were ubiquitously observed  \cite{dennard1974design, pelgrom1989matching}. Applying Dennard scaling and differentiating Eq.~\ref{eq:energy_reliability} with respect to $L$, one can find that shrinking the multiplier pipeline stage studied in Fig.~\ref{fig:energy_fig} will essentially always make it more efficient, at least until $\sigma$ is increased to values that likely extend past the regime in which Eq.~\ref{eq:energy_reliability} is accurate. However, modern logic circuits do not obey Dennard scaling. Over the last decade or two, the reduction of $C$ with $L$ has slowed significantly \cite{irds2024moremoore}, while the increase of $\sigma$ with $1/L$ has become more severe \cite{kuhn2011process}. This pushes $L^*$ up; consequently, the latest process nodes may have $L < L^*$.

Eq.~\ref{eq:energy_reliability} is a physically derived model, built from first principles based on the ordinary differential equations that govern the dynamics of a subthreshold logic gate. Because of these physical origins, Eq.~\ref{eq:energy_reliability} is nearly entirely determined by theory and relies on only two parameters that must be fit to simulation data. Specifically, as we elaborate later in this manuscript, we determine $\pi_{\ell}$ and $\rho$ by matching our model to Monte Carlo simulation results. Both parameters describe how signals propagate through logic circuits and are therefore strongly topology-dependent; one would not expect theory alone to describe them.

This paper's supplementary material (SM) walks through all steps of the derivation of Eq.~\ref{eq:energy_reliability} and carefully validates it against numerical simulations. The rest of this manuscript will provide a brief sketch of these developments, focusing on clarifying the parameter regime in which Eq.~\ref{eq:energy_reliability} is valid. We will begin by precisely stating the optimization problem that Eq.~\ref{eq:energy_reliability} solves, which balances the energy lost to leakage and charging given a desired level of logical reliability. Next, we show that a simple analytical formula connects a circuit's clock period to its dynamic error rate, enabling an approximate closed-form solution to this problem. We then validate this model against massive Monte Carlo simulations, during which we evaluate the subthreshold I-V characteristic a staggering $\sim 10^{17}$ times. Finally, we will conclude by exploring the potential implications of ultra-low-power logic on computer architecture at large, specifically as applied to AI ASICs.

\subsection{Leakage, charging, and logical errors}

To derive Eq.~\ref{eq:energy_reliability}, we first developed a model of how a logic circuit's energy consumption $E$ varies with the operating voltage $V_{dd}$, the allowable error rate $p$, and the strength of process variations $\sigma$. For a given input and realization of process variation, the energy consumed may be calculated by integrating the power drawn from the circuit's supply over its clock period $S$; $E$ is the average of this quantity over all possible inputs and realizations of process variation. For CMOS digital logic circuits in particular, a simple functional form captures the dependence of $E$ on $V_{dd}$, $\sigma$, and $S$,
\begin{equation}\label{eq:cmos_e}
 \frac{E\left[V_{dd}, p, \sigma \right] }{C V_{dd}^2} \propto 1 + \frac{1}{\rho} e^{-V_{dd}/V_T} e^{\sigma^2} \mathcal{T} \left[p, \sigma \right]
\end{equation}
Here, we've defined $\mathcal{T}$, which is simply the circuit's clock period measured in units that scale with the delay of an average logic gate,
\begin{equation}\label{eq:natural_time}
 e^{-V_{dd}/V_T} \frac{V_{dd} C}{I_0 e^{\left(\mu_n + \mu_p \right)/2 - \sigma^2/2}} \mathcal{T} = S
\end{equation}
where $C$ and $I_0$ are capacitance and current scales associated with the logic circuit.

The first term in Eq.~\ref{eq:cmos_e} represents the contribution of charging to the total energy consumption of a logic circuit, while the second comes from leakage. The overall $1/V_{dd}^2$ scaling on the LHS of Eq.~\ref{eq:cmos_e} and this exponentially rising leakage term pull in opposite directions, implying that there is a value of $V_{dd}$ ($V^*$) that optimizes Eq.~\ref{eq:cmos_e}. See SM Sec.~\ref{sec:sm_energy} for a detailed derivation of this functional form for $E$.

The definition of $\mathcal{T}$ in Eq.~\ref{eq:natural_time} was chosen to extract the dominant $V_{dd}$ dependence from the clock period. The first factor in Eq.~\ref{eq:natural_time} reflects that the ``on" current of subthreshold transistors grows exponentially with $V_{dd}$, driving logic-gate delays and, therefore, the required value of $S$ down. Conversely, a larger $V_{dd}$ means proportionately more charge must be moved to switch a logic gate, which lengthens $S$; this effect is responsible for the linear factor. As a result, $\mathcal{T}$ depends only weakly on $V_{dd}$; Eq.~\ref{eq:cmos_e} neglects this weak dependence. See SM Sec.~\ref{sec:sm_sub_delay} for an exhaustive discussion of delays in subthreshold logic gates.

$\mathcal{T}$ depends on $p$ and $\sigma$ because the clock period controls the probability that a given circuit will miss timing. A circuit misses timing when its delay (the time it takes for signals to propagate from inputs to outputs) exceeds the clock period, so it has not settled to the correct output when it is interrogated. Process variations cause timing misses by creating unusually slow paths through the circuit.

A circuit that misses timing introduces a dynamic error into a computation. If this happens with probability $p_{\text{dyn}}$, then the overall error probability $p$ may be written as,
\begin{equation}\label{eq:error_breakdown}
    p = p_{\text{dyn}} \left( 1 - p_{\text{stat}}\right) + p_{\text{stat}}
\end{equation}
where $p_{\text{stat}}$ is the probability of a static error, which depends on $V_{dd}$ and $\sigma$ in a simple and known way \cite{mccourt2026reliable}. More precisely, $p_{\text{dyn}}$ is the probability of a circuit emitting a dynamic error given that it has not emitted a static one (see SM Sec.~\ref{sec:delay_dist}).

Note that we have explicitly ignored noise-induced (stochastic) errors in our definition of Eq.~\ref{eq:error_breakdown}. Stochastic errors become relevant as the energy scales in a computing system approach $k_B T$ and are commonly considered in studies of computation at thermodynamic limits \cite{freitas2021stochastic, wolpert2019stochastic}. However, even when running at voltages near $V_T$, real CMOS circuits compute at energy scales far above $k_B T$ because each dynamic node carries a capacitance hundreds of times larger than the thermodynamic capacitance $C_T = e^2/k_B T \approx 6\,\text{aF}$, making noise-induced errors exceedingly rare \cite{freitas2021stochastic, freitas2026taming, gopal2022large} (see SM Sec.~\ref{sec:delay_dist}).

Eqs.~\ref{eq:cmos_e} - ~\ref{eq:error_breakdown} specify an optimization problem that can be solved for $V^*$, the value of $V_{dd}$ that corresponds to the minimal energy consumption $E^*$ for a particular value of $p$ and $\sigma$,
\begin{equation}\label{eq:e_prob}
    \begin{gathered}
        V^* \left[ p, \sigma \right] = \argmin_{V_{dd}} E\left[ p, \sigma, V_{dd} \right] \\
        E^* \left[ p, \sigma \right] = E\left[ p, \sigma, V^* \right]
    \end{gathered}
\end{equation}

The main challenge in solving Eq.~\ref{eq:e_prob} is finding an explicit form for $\mathcal{T} \left[ p, \sigma \right]$. While it is intuitive that timing, error rates, and variation strength are connected, making this relationship precise requires understanding the probability distribution of a logic circuit's delay under process variation.

\subsection{Clock period vs dynamic error probability}

The key technical development in this work was an approximate closed-form expression that connects a subthreshold logic circuit's clock period to its dynamic error rate. As noted previously, at the optimal operating points indicated in Fig.~\ref{fig:energy_fig} (b), circuit failure is overwhelmingly dynamic so that we may take
\begin{equation}
  p \approx p_{\text{dyn}}
\end{equation}

In this ``dynamically dominated '' regime, we derived a relationship that approximately connects $\mathcal{T}$, $p$, and $\sigma$,
\begin{equation}\label{eq:clock_period}
 \mathcal{T} \approx m\, \ell \left( 1 + \xi \right)
\end{equation}
$m \ell$ is the mean delay through the circuit's longest critical paths, and $\xi$, given in Eq.~\ref{eq:clock_excess}, is the fractional slack that must be added to the clock period on top of this mean to achieve an error rate of $p$. Eq.~\ref{eq:clock_period} neglects a correction of relative size $\sim V_T/V_{dd}$, which is the source of the weak $V_{dd}$ dependence of $\mathcal{T}$ mentioned previously.

Eq.~\ref{eq:clock_excess} has two distinct regimes in which $\xi$ scales differently with $z$. In the ``early '' regime, where $\eta z/\sqrt{\ell} \ll 1$, $\xi$ is dominated by Gaussian deviations in the circuit's delay distribution. Here, $\xi$ shrinks as $1/\sqrt{\ell}$, as expected from the central limit theorem. Further into the tail, this Gaussian behavior breaks down: as $p$ decreases, the term proportional to $\eta$ begins to dominate, and $\xi$ grows more quickly with $z$. Physically, this reflects the long tail of the transistor-conductivity distribution (Eqs.~\ref{eq:current} and~\ref{eq:thresh_var}). $\eta$, an order-1 parameter that depends on $\sigma$, quantifies the circuit-level effect of this long tail.

The critical path of a circuit is the chain of logic gates whose switching directly determines the settling time of the circuit's slowest output (see SM Sec.~\ref{sec:sm_crit_path}). Its composition depends on the circuit's topology and on the sequence of inputs the circuit has been exposed to. For a given topology, certain input patterns activate the deepest possible critical paths, of length $\ell$.

Eq.~\ref{eq:clock_period} is a \emph{coarse-grained} model: it assumes that the only structural detail that matters to the statistics of a logic circuit's delay is how many gates are on its critical path. In reality, the delay is also set by the specific sequence of switching transitions that was triggered. Each switch of a NAND gate's output, from 0 to 1 or vice versa, is one of 5 distinct events, determined by the input voltages the gate sees and the initial state of its internal dynamic degrees of freedom (see SM Sec.~\ref{sec:5t_nand}). These events have slightly different dynamic properties, and the sequence of events along a critical path is set in detail by how the circuit is wired and what inputs it is processing. Eq.~\ref{eq:clock_period} averages over these possibilities instead of accounting for them in detail; $\sigma_{in}$, which sets a floor on timing variability, reflects this ignorance. This approximation becomes less accurate as $\sigma$ decreases. Weaker process variations wash out less of the circuit's structure, so a larger share of the timing variability in Eq.~\ref{eq:clock_excess} comes from $\sigma_{in}$, which captures this structure only approximately.

Moreover, Eq.~\ref{eq:clock_period} is a \emph{tail model}: it assumes that $\mathcal{T}$ is large enough (and $p$ small enough) that only the longest critical paths in the circuit are relevant. This assumption imposes an upper bound on the $\sigma$ values for which Eq.~\ref{eq:clock_period} is valid. As $\sigma$ grows, the delay of each logic gate in a critical path varies more relative to its mean, and it becomes increasingly likely that a critical path of length $\ell - 1$ is as slow as one of length $\ell$.

\begin{figure}
 \centering
 \includegraphics[width=0.8\linewidth]{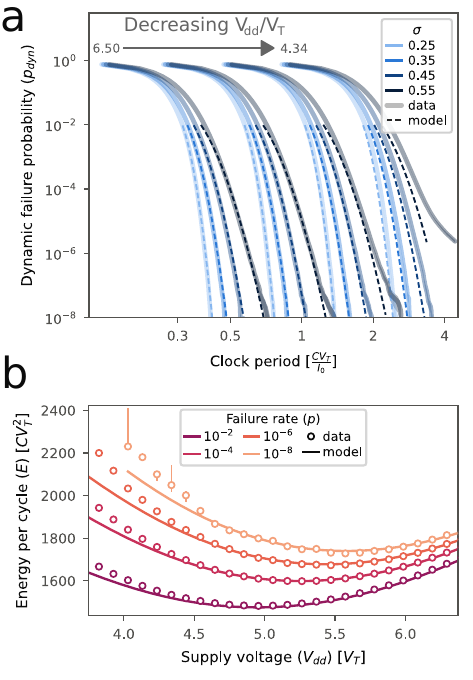}
 \caption{\textbf{An analytical model for the distribution of delays through low-voltage CMOS circuits. (a)} The probability of dynamic failure for the $h=3$ pipeline stage vs. the chosen clock period, as a function of $V_{dd}$ and $\sigma$. The solid curves show the results of our extensive monte-carlo simulations, while the dashed curves show the predictions of our analytical model (Eq.~\ref{eq:clock_period}). The analytical model works well in the frequent failure regime; deeper in the tail, near-static failure effects lead to error rates that exceed the predictions of theory. \textbf{(b)} Pipeline stage energy consumption vs operating point for $h=3$. The points show exact simulation results, while the lines show model predictions generated using Eqs.~\ref{eq:cmos_e} and ~\ref{eq:clock_period}. }
 \label{fig:tail_fig}
\end{figure}

Starting from an exact prescription for $p_{\text{dyn}}$ in terms of a sum over all possible critical paths, the coarse-graining and tail approximations yield a  timing model that works well for intermediate values of $\sigma$,
\begin{equation}\label{eq:tail_dist}
 p_{\text{dyn}} \approx \pi_{\ell} S_{\ell}(\mathcal{T})
\end{equation}
where $S_{\ell}\left( \mathcal{T} \right)$ is the probability that the delay along a critical path of length $\ell$ will exceed the clock period (see SM Sec.~\ref{sec:sm_crit_path}).

Eq.~\ref{eq:tail_dist} leads to Eq.~\ref{eq:clock_period} via an explicit form for $S_{\ell}$. For ``thin '' circuits like the multiplier pipeline stage, where it is highly unlikely that multiple long paths of gates will have delays near that of the critical one, we may make the approximation,
\begin{equation}\label{eq:uncond}
 S_{\ell}(\mathcal{T}) \approx 1 - F_{\ell} \left( \mathcal{T}\right)
\end{equation}
where $F_{\ell} \left( \mathcal{T}\right)$ is the cumulative distribution function of the delay through $\ell$ logic gates, marginalized over a uniform distribution of all the different transitions each gate can make.

In general, $F_{\ell}$ differs from $S_{\ell}$ because $S_{\ell}$ models the delay through a chain of $\ell$ gates that also happens to be the critical path, while $F_{\ell}$ simply models the delay through any chain of $\ell$ gates. If a circuit is not thin and often has multiple paths only slightly faster than the true critical path, then $S_{\ell}$ will be biased toward longer delays than $F_{\ell}$.

Fortunately, even for circuits in which multiple paths often compete for criticality, a formula identical to Eqs.~\ref{eq:tail_dist} and~\ref{eq:uncond} can be used to model the critical path delay, with $\pi_{\ell}$ taking on a new interpretation (see SM Sec.~\ref{sec:sm_wide} for details).

We developed an approximate analytical form for $F_{\ell}$ in two steps. First, we derived relations governing delay through single logic gates (SM Sec.~\ref{sec:sm_sub_delay}). Then, we used these relations to construct the distribution of delays through a chain of gates via moment matching (SM Sec.~\ref{sec:sm_chain_delay}). Both steps were technically involved and relied repeatedly on the smallness of $V_T/V_{dd}$. The result was a shifted log-normal \cite{crow1988lognormal} model for $F_{\ell}$; inverting this model yields Eq.~\ref{eq:clock_period}.

Together, Eqs.~\ref{eq:clock_period} and~\ref{eq:cmos_e} completely specify how the energy consumption of a low-voltage logic circuit depends on $V_{dd}$, $p$, and $\sigma$. Eq.~\ref{eq:energy_reliability} results from approximately minimizing this energy over $V_{dd}$. The exact optimum is only known in terms of the Lambert W function; Eq.~\ref{eq:energy_reliability} approximates it in the limit that $V^*/V_T$ remains modest (see SM Sec.~\ref{sec:sm_e_tradeoff} for details). As a result, Eq.~\ref{eq:energy_reliability} increasingly mis-estimates $E^*$ as $V^*$ grows, which is why the fit shown in Fig.~\ref{fig:energy_fig} (b) degrades for deeper pipeline stages.

\subsection{Numerical validation of the analytical model}

To evaluate the accuracy of Eq.~\ref{eq:energy_reliability}, we conducted a large-scale Monte Carlo simulation that brute-forced the exact solution to Eq.~\ref{eq:e_prob}. Fig.~\ref{fig:energy_fig} (b) shows that the model (dashed lines) closely matches the data (solid lines).

Our monte-carlo experiment proceeded in two steps. For a given circuit topology, we first simulated the distribution of circuit delay times as a function of $V_{dd}$ and $\sigma$, allowing us to estimate $\mathcal{T} \left[ p, \sigma \right]$. We then used $\mathcal{T}$ as the input to a second set of simulations that measured $E\left[ V_{dd}, p, \sigma \right]$, from which $V^*$ and $E^*$ were straightforwardly identified.

To measure $\mathcal{T} \left[ p, \sigma \right]$, we repeatedly simulated the exact dynamics of the logic circuit of interest under different combinations of input voltages and process-variation realizations. Specifically, for each Monte Carlo trial, we sampled current parameters for each transistor in our circuit from the process-variation distribution specified by Eqs.~\ref{eq:current} and~\ref{eq:thresh_var}. Then, we sampled a set of binary input vectors (0 or 1 for each input wire, applied as a voltage of 0 or $V_{dd}$) and measured the circuit's settling time for each input applied in sequence. Settling time was defined as the last time an output node reached a voltage consistent with a logical 0 or 1. If the final output voltages were inconsistent with the logic function the circuit was designed to compute (an output that should have been 0 was actually 1, or vice versa), the trial was flagged as a static failure. The resulting ensemble of measurements gave us estimates of both the static failure probability and the probability that the circuit's delay would exceed a given clock period. The same simulation pipeline was employed in the characterization of $E$. We carried out each measurement by integrating the logic circuit's equations of motion using a specialized ODE solver deployed on a supercomputer (see Methods).

Fig.~\ref{fig:tail_fig} (a) compares the values of $\mathcal{T} \left[ p, \sigma \right]$ identified via our monte-carlo procedure to Eq.~\ref{eq:clock_period} for our MAC pipeline stage. For large $V_{dd}$ and small $\sigma$, agreement is excellent, even deep in the tail (see SM Sec.~\ref{sec:sm_tail_law}).

Eq.~\ref{eq:clock_period} has a single topology-dependent empirical parameter, $\pi_{\ell}$, which we identified by fitting to the simulation data. It is remarkable that such a simple formula, with only one free parameter, can model the delay statistics of a logic circuit made up of hundreds of transistors across many operating conditions. This agreement is not specific to the MAC pipeline stage: SM Sec.~\ref{sec:sm_wide} shows that Eq.~\ref{eq:clock_period} also accurately models the delay distributions of a wide range of other subthreshold CMOS logic circuits.

As $V_{dd}$ decreases and $\sigma$ increases, Eq.~\ref{eq:clock_period} begins to under-predict deep-tail failure probabilities. These deviations result from \emph{near-static failures}. Static failures occur when a large cluster of gates, imbalanced by process variation, loses the ability to restore drooping input voltages towards the rails \cite{mccourt2026reliable}. A near-static failure is a cluster of imbalanced gates large enough to cause significant droop, but not large enough to cause a logical inversion. A gate with a drooping output drives downstream gates more weakly, leading to chain delays much longer than those predicted by $F_{\ell}$, which assumes that inputs sit exactly at the rails.

In practice, these unmodeled near-static failures are unimportant because $V^*$ sits above the $V_{dd}$ values at which they become relevant. Fig.~\ref{fig:tail_fig} (b), which compares our approximate model for $E$ to simulation results, illustrates this: the model fits very well for $V_{dd}$ in the vicinity of and above $V^*$, and only starts to under-estimate the contribution of leakage far below the optimum (see SM Sec.~\ref{sec:sm_e_tradeoff}).

\subsection{Discussion}

Arithmetic circuits capture all the physical phenomena relevant to studying energy-reliability tradeoffs in the frequent-failure regime, and were therefore a natural starting point for analyzing reliably-unreliable hardware. Understanding failure in logic circuits requires modeling both static and dynamic failures, as well as how each failure mechanism interacts with the leakage-charging tradeoff. Failures in other types of circuits on an AI chip are driven by the same principles.

As such, we expect the theoretical tools developed in this manuscript to be readily applicable to resolving the energy-reliability tradeoffs of other critical circuits, like interconnects. Interconnects are the circuits responsible for shuttling bits of information around a chip via wires. Reducing interconnect voltage swings would yield large system-level energy savings for AI ASICs, which generally spend most of their energy budget on interconnect.

Presently, interconnect voltage swings are limited by reliability; in a reliably-unreliable processor, they could plausibly be pushed down significantly. In a traditional processor, interconnect swings must stay large to overcome process variations in the buffer and receiver circuitry, as well as stray coupling to other wires. From a resilience perspective, interconnect circuits are subject to the same static failure physics as logic. As such, if process variations are the dominant concern for low-voltage interconnects, their swings could be pushed down to the static failure floor ($3$--$5\, V_T$).

If our reliably-unreliable design philosophy can also be applied to interconnect, it may be possible to reduce the energy consumption of most of the circuitry in an AI chip by more than an order of magnitude. This would open up interesting opportunities in computer architecture. For example, with substantially less heat dissipated by logic and interconnect, it may be possible to build 3D stacks of mixed compute/memory dies that maintain high throughput without overheating. A 3D architecture may also be routed more efficiently than a 2D one, further increasing the energy savings of a reliably-unreliable architecture.

Even further energy savings may be found by operating reliably-unreliable hardware at cryogenic temperatures, where $V_T$ is much smaller. Unfortunately, the process variation strength parameter $\sigma$ tends to scale inversely with temperature because threshold-voltage variations stay roughly constant in absolute terms as temperature drops \cite{hart2020characterization}. Because a single failure can bring down a conventional processor, building large cryo-CMOS chips becomes increasingly challenging as temperatures are reduced. Cryogenic reliably-unreliable processors would face no such limitation; instead of failing outright, they may have to be operated at slightly higher voltages (relative to $V_T$) as temperatures are lowered to maintain some desired error rate.

Importantly, the system-level energy savings that reliably unreliable hardware may enable need not come at the cost of speed. A common misconception is that subthreshold logic is inherently slow. In reality, subthreshold logic is only slow when it is built from high-threshold devices that were optimized for $1\,\text{V}$ operation. \emph{Extremely low threshold} transistors (with $V_{th}$ near $V^*$) can be leveraged to keep the ``on" currents in a low-voltage chip close to those in conventional implementations. This comes at no cost to energy efficiency: lowering the threshold voltage increases leakage currents and logic speed by the same factor, so leakage energy per operation is unchanged (Eqs.~\ref{eq:cmos_e} and~\ref{eq:natural_time}). Combined with the fact that low-voltage logic does not have to move as much charge around as high-voltage logic, it becomes plausible that a reliably-unreliable chip could operate at speeds similar to existing processors.

Overall, our results suggest that large gains in energy efficiency could be achieved by applying the reliably-unreliable design philosophy advocated here to each part of an AI computing system. Although much work remains, the relevant research questions are well defined, and the potential payoff is considerable.

\section*{Methods}

\subsection*{Circuit and device model}

The results presented in Figs.~\ref{fig:energy_fig} and~\ref{fig:tail_fig} result from analyzing the pyramidal unit cell that makes up a pipelined carry-save multiplier (Fig.~\ref{fig:energy_fig}a). We considered pipeline stages with $h = 1$ to $3$ rows of full adders, with a simple flip-flop on each output. The inputs to the unit cell, partial products and results being passed from registers in upstream stages, were modeled as ideal voltage sources at $0$ or $V_{dd}$.

We compiled each pyramid down to NAND gates, which were implemented using a new 5-transistor subthreshold-optimized circuit design that we developed as part of this work. In subthreshold, the standard 4-transistor CMOS NAND gate behaves poorly. For some input combinations, the intermediate node between its two NMOS transistors is left nearly floating and can take exponentially longer to settle than the gate's output (SM Sec.~\ref{sec:4t_nand}). Because the output is coupled to this slowly varying node, the gate leaks excessively and drives downstream gates more weakly. We fixed this by adding a fifth (PMOS) transistor that ties the intermediate node to the supply whenever the bottom NMOS transistor is off. The resulting gate settles quickly for every combination of inputs (SM Sec.~\ref{sec:5t_nand}).

In both our theory and simulations, we described each transistor using the subthreshold model in SM Sec.~\ref{sec:sm_sub_delay}, with $n = 1$, $\mu_n = 0$, and $\mu_p = \ln 0.7$. Each node in the circuit was loaded by the same capacitance $C$. This simple model is reasonable: compiling to NAND gates results in a small, fairly uniform fan-out (1--3 gates), and the capacitance of modern logic is typically dominated by wiring, which cannot be modeled in detail without a physical layout.

\subsection*{Monte-carlo procedure}

The primary object of interest in the monte-carlo experiments performed in this work was the probability distribution of delays through a logic circuit. We measured this distribution via brute-force simulation: we sampled a strength for every transistor in the circuit, and then applied a sequence of 40 random input vectors, holding each one long enough for even very slow transitions to settle.

We measured the delay for each input vector by recording the last time the circuit's output switched from 0 to 1 or vice versa. To decide whether an output read as 0 or 1, we used a decision level specific to each sampled circuit: halfway between the lowest voltage any output settled to while carrying a logical 1 and the highest voltage any output settled to while carrying a logical 0. A circuit whose logical 1 and logical 0 levels overlapped has no decision level that can distinguish its outputs; we counted these circuits as static failures.

We then used these delay distributions to measure the average energy consumption of a circuit running at an error rate of $p$ given process variations with strength $\sigma$. For each combination of $V_{dd}$, $\sigma$, and $p$, we first identified the clock period required to achieve an error rate of $p$ via Eq.~\ref{eq:error_breakdown}: $p_{\text{stat}}$ was the fraction of sampled circuits that failed statically, and $p_{\text{dyn}}$ was read off the delay distribution of the remaining circuits. We then simulated a new set of circuits using the same procedure. We recorded the energy delivered by the power supply between each input change and the end of the clock period. $E$ was taken to be the average of this energy over all circuits and inputs. To account for the uncertainty in each clock period, we repeated this measurement for clock periods obtained from bootstrap resamples of the original set of circuits.

\subsection*{Numerical simulation}

An enormous number of transient simulations were required to characterize the exact energy-reliability tradeoffs in our multiplier circuit and validate our theory. To maximize the number of simulations we could achieve in a fixed amount of time, we wrote a custom circuit simulator that implemented a fourth-order Rosenbrock method (Rodas4 \cite{wanner1996solving}): a stiff solver suited to the exponential subthreshold I-V relations. We have made our optimized C++ numerical core and Python front end available on GitHub \cite{project_ekv}.

\subsection*{Scale of the simulations}

We measured delay distributions on a grid of 3 pipeline depths ($h = 1$ to $3$), 35 supply voltages ($V_{dd} = 3$ to $6.5\, V_T$), and 12 process variation strengths ($\sigma = 0.2$ to $0.55$). At each point on this grid, we sampled $\sim 10^7$ circuits and applied 40 input vectors to each, allowing us to resolve delay distributions down to probabilities of $\sim 10^{-8}$. This required $\sim 10^5$ core-hours across three academic computing clusters. The energy measurements were far less demanding: because $E$ is an average rather than a tail probability, we can estimate it precisely from far fewer simulations.

\subsection*{Fitting}

We fit only two parameters to simulation data: $\pi_{\ell}$ and $\rho$. For each pipeline depth $h$, we found $\pi_{\ell}$ by fitting Eq.~\ref{eq:tail_dist} to the measured $p_{\text{dyn}}$ across all values of $V_{dd}$ and $\sigma$ at once.  Similarly, we identified $\rho$ by fitting Eq.~\ref{eq:cmos_e} to the measured energies, using only the points within a few sweep steps of the energy minimum at each $\sigma$ and $p$.

\section*{Declarations}

\subsection*{Data and Code Availability}

The complete codebase used to produce the results presented in this manuscript is publicly available \cite{er_code}. It contains our Monte Carlo simulations, the implementation of our analytical model, and the scripts that process the simulation output and generate every figure in this manuscript. The circuit simulations were performed with our open-source simulator \cite{project_ekv}. The figure scripts rely on summary data \cite{er_summary_data}, which records the delay distributions and energy measurements extracted from our simulations. The raw Monte Carlo data are also available; this dataset is several terabytes, is held in archival storage and can be restored on request, and may be probed by running the command \texttt{aws s3 ls s3://energy-reliability-data/ --request-payer requester} through the AWS CLI.

\subsection*{Author Contributions}
TM conceptualized, designed, executed, and interpreted the results of the experiments conducted in this work. ILC and IF provided advice throughout the project and helped compose the manuscript.

\subsection*{Competing Interests}
All authors declare no competing interests.

%% file: appendix_content.tex
\section{Overview}

\begin{figure}
    \centering
    \includegraphics[width=0.75\linewidth]{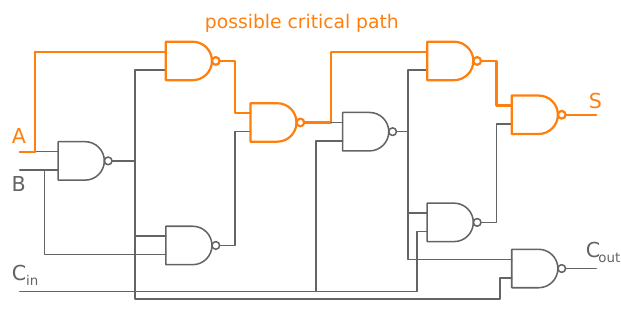}
    \caption{\textbf{A possible critical path in a CMOS full-adder.} A full adder sums 3 input bits (A, B, and $C_{in}$) to produce two outputs (the sum $S$ and the carry $C_{out}$). It can be implemented using 9 NAND gates, some of which will be involved in a critical path connecting a single input to a single output that governs the total delay associated with the adder. A possible critical path for this circuit is shown in orange. In principle, for a particular pattern of inputs and physical realization of the circuit, any possible path through the circuit's DAG could be the critical path.}
    \label{fig:crit_path}
\end{figure}

CMOS combinational logic circuits compute by propagating voltage signals from inputs to outputs through a directed-acyclic graph (DAG) of logic gates. An example of this is shown in Fig.~\ref{fig:crit_path}; a full adder, which adds three base-2 digits, can be implemented using a DAG of NAND (not-AND) gates.

Each logic gate in a circuit takes a finite amount of time to respond to a change in its inputs: these delays add up along the slowest path though a circuit (its \emph{critical path}) to produce the total \emph{delay} of the combinational circuit. An example of a possible critical path is shown by the orange gates in Fig.~\ref{fig:crit_path}. While other gates could have been involved in the computation of the outputs, they did not ultimately have an effect on the time at which the answer was decided.

From a circuit designer's perspective, the makeup of and delay associated with a logic block's critical path is random because it depends on quantities not known at design time. Namely, the critical path delay depends both on the specific set of inputs the circuit is processing and the physical properties of the particular transistors used to implement the logic in silicon. Even if they were intended to be identical, ever transistor on a chip ends up being slightly different due to manufacturing \emph{process variations} (PV).

The randomness associated with logic delays strongly affects the design of a computing system because it limits the \emph{clock period} of the computer. The clock period fixes the time at which the outputs of a block of logic are queried for the answer to a computation. If the outputs are not settled by the time the clock period is elapsed, then an error will be introduced into the logic and propagated into upstream computations. The clock period must therefore be chosen to be long enough so that errors are sufficiently rare that a useful computer can be built.

Because the energy lost to leakage currents scales with clock period, the randomness inherent to logic circuit delays introduces an explicit energy-reliability tradeoff in digital logic circuits. This tradeoff becomes increasingly important as voltages are scaled down because logic becomes slower (on average) and also more sensitive to PV (and therefore more random).

Main text Eq.~\ref{eq:energy_reliability} makes this energy-reliability tradeoff explicit for subthreshold logic; the purpose of this SM is to walk through the derivations that produced this relation. First, in Sec.~\ref{sec:delay_dist} we will formalize the notion of the critical path of a combinational logic circuit and introduce an approximate form for the distribution of logic delays that is amenable to analytical progress. Then, in Sec.~\ref{sec:sm_sub_delay}, we will flesh out this analytical delay model by developing approximate solutions for the dynamics of logic gates as a function of the (random) parameters of their underlying transistors. Then, in Sec.~\ref{sec:sm_energy} we will fuse our analytical delay model with another one that connects clock period and energy consumption to produce Eq.~\ref{eq:energy_reliability}.

\section{Logical error probabilities in CMOS logic}\label{sec:delay_dist}

We quantify the probability that a logic circuit will output an erroneous value via $p$, the probability that the outputs of a circuit $Y$ are different than the circuit's designed logical function $f(\cdot)$ applied to its inputs $X$,
\begin{equation}
    p \equiv \mathbb{P} \left(Y \neq f(X) \right)
\end{equation}

In practice, there are two distinct reasons that a logic circuit may produce the wrong answer: dynamic failures, and static failures. Dynamic failures occur when the clock period $T$ was simply too short given the critical path delay associated with a particular configuration. In the case of dynamic failure, we could have gotten the right answer from the circuit if we had just waited longer to look at its outputs. Alternatively, if a circuit is sufficiently severely impacted by process variation, it is possible that it will actually settle to the wrong answers. In this case, we will get the wrong answer from the circuit no matter how large we make $T$. We call this second case a static failure.

We can write $p$ in terms of the dynamic and static failure probabilities separately. In particular, define,
\begin{align}
\begin{split}
    p_{\text{dyn}} =& \mathbb{P} \left(\tau_{cp} > T | \: \text{not stat} \: \right)\\
    p_{\text{stat}} =& \mathbb{P} \left( \text{stat} \right)
\end{split}
\end{align}
where $\tau_{cp}$ is the settling time of the circuit's slowest output, and ``stat'' is the event that a circuit fails statically. Throughout, $t$ denotes physical time, while $\tau_{cp}$, the clock period $T$, and all other delays are measured in the dimensionless time $\tau$ of Eq.~\ref{eq:nand_dimless_time}. We can then write $p$ in terms of the new variables,
\begin{equation}\label{eq:failure_factor}
    p = p_{\text{dyn}} \left( 1 - p_{\text{stat}}\right) + p_{\text{stat}}
\end{equation}

We developed a complete understanding of static failure in subthreshold circuits in our previous paper. $p_{\text{stat}}$ can be computed analytically and depends on the number of gates in the circuit, the logic voltage, and the strength of process variations. The analytical form for $p_{\text{stat}}$ is nearly independent of circuit topology.

This SM is focused on building an analytical model for the \emph{tail behavior}  $p_{\text{dyn}}$, i.e the shape of $p_{\text{dyn}}$ when $p_{\text{dyn}} \ll 1$.  We are interested in the tail because the tail controls the statistics of infrequent events, which correspond to rare errors in a computational system.

\subsection{The critical path delay}\label{sec:sm_crit_path}

The critical path of a logic block is the sequence of gate switching events that were directly responsible for the settling of the circuit's slowest output.

The concept of the critical path is most easily clarified via the description of a procedure for identifying it. To identify the critical path of a logic block processing a particular set of inputs, start at the output of the circuit that was last to settle to its final state. Label the logic gate associated with this output $k$, and the time at which it settled $\tau_k$. Let the set of gates that drive the inputs of gate $k$ be $J$. Among the gates in $J$, identify the one whose switching forced the final transition of $k$. Label this gate $j$, and the time associated with the forcing transition $\tau_j$. The delay $D_k$ associated with logic gate $k$ is then,
\begin{equation}
    D_k = \tau_k - \tau_j
\end{equation}
Then, step back to gate $j$ and repeat the same procedure using its parents to identify $D_j$. Keep repeating this until you reach a gate whose inputs never force a transition of its outputs. The sequence of child nodes that you visit are the critical path of the circuit $\mathcal{P}$, and the associated delay is,
\begin{equation}
    \tau_{cp} = \sum_{i \in \mathcal{P}} D_i
\end{equation}

Identifying the set of all possible critical paths for some circuit $\mathcal{C}$, we may write,
\begin{equation}\label{eq:crit_path_dyn}
    p_{\text{dyn}} = \sum_{\mathcal{P} \in \mathcal{C}} \mathbb{P} \left( \tau_{cp} > T | \: \text{$\mathcal{P}$ is critical} \:\right) \mathbb{P} \left(\text{$\mathcal{P}$ is critical}\right)
\end{equation}

Eq.~\ref{eq:crit_path_dyn} is exact, it is not particularly useful. For example, there is no straightforward way (other than direct numerical simulation) to look at a circuit and determine the probability that any given path through it will be critical.

To make analytical progress, we will consider the following \emph{coarse-graining} of Eq.~\ref{eq:crit_path_dyn},
\begin{equation}\label{eq:p_dyn_coarse}
    p_{\text{dyn}} \approx \sum_{\ell' \leq \ell} S_{\ell'}(T) \pi_{\ell'}
\end{equation}
where $\ell$ is the length of the longest critical paths, and which relies on the quantities,
\begin{align}
    \begin{split}
        S_{\ell'} (T) =& \mathbb{P} \left( \tau_{cp} > T | \: \text{critical path has length } \ell' \right) \\
        \pi_{\ell'} =& \mathbb{P} \left( \text{critical path has length } \ell' \right)
    \end{split}
\end{align}

The assumption made in going from Eq.~\ref{eq:crit_path_dyn} to Eq.~\ref{eq:p_dyn_coarse} is that the only structural detail that significantly affects the delay distribution of a critical path is its length. Mathematically, this corresponds to the approximation $\mathbb{P} \left( \tau_{cp} > T | \: \text{$\mathcal{P}_1$ is critical} \:\right) \approx \mathbb{P} \left( \tau_{cp} > T | \: \text{$\mathcal{P}_2$ is critical} \:\right)$ as long as $\mathcal{P}_1$ and $\mathcal{P}_2$ are of equal length.

This is obviously not exactly true: the precise critical path delay depends in a detailed way on a circuit's topology. For example, the response time of a logic gate depends on which transition is being triggered. A NAND gate will always rise faster if both of its inputs drop to ground simultaneously compared to the case where only one input drops and the other stays high. The types of transitions that are triggered along a critical path are a function of how its gates are wired to other gates in the circuit and also the circuit's input voltages.

However, in practice it is reasonable to imagine that PV may be sufficiently strong to render these topological details irrelevant, and that Eq.~\ref{eq:p_dyn_coarse} may be a good model of $p_{\text{dyn}}$ for a real circuit. Concretely, while it may be true that the rise time of a nominal NAND gate is $\sim 2 \times$ faster for its fastest set of inputs compared to the slowest, if PV relatively frequently leads to gates being $5-10 \times$ faster or slower than the median, this detail may not effect the overall shape of $p_{\text{dyn}}$ enough to be practically relevant.

A useful feature of Eq.~\ref{eq:p_dyn_coarse} is that it leads directly to a simplified form for the tails of $p_{\text{dyn}}$. We can re-write Eq.~\ref{eq:p_dyn_coarse} as,
\begin{equation}
    p_{\text{dyn}} \approx \pi_{\ell} S_{\ell} (T) \left( 1 + \sum_{\ell' < \ell} \epsilon_{\ell'} (T)\right)
\end{equation}
where we've defined the \emph{tail-parameter} $\epsilon_{\ell'}$,
\begin{equation}
    \epsilon_{\ell'} = \frac{S_{\ell'}(T) \pi_{\ell'}}{S_{\ell}(T) \pi_{\ell}}
\end{equation}

For values of $T$ in the tail of $p_{\text{dyn}}$, $\epsilon_{\ell'}$ decreases as $\ell'$ shrinks away from $\ell$. As critical paths get shorter, they become less and less likely to produce long delays compared to the longest paths possible for a given circuit.

If the tail of $p_{\text{dyn}}$ is entirely dominated by the longest critical paths (all $\epsilon_{\ell'} =0$), than we arrive at a particularly simple form for the tails of $p_{\text{dyn}}$,
\begin{equation}
    p_{\text{dyn}} \approx \pi_{\ell} S_{\ell} (T)
\end{equation}

\subsection{Modeling the critical path}

For Eq.~\ref{eq:p_dyn_coarse} to be useful, an explicit form for $S_{\ell}$ must be derived: in this work, we will develop a candidate for circuits made up of NAND gates.

Our approach will be to first develop analytical expressions for the delay of an individual NAND gate under different input conditions, and then use them to develop $F_{\ell}$, an approximate form for the distribution of the delay through a length-$\ell$ chain. Note that $F_{\ell}$ conceptually differs from $S_{\ell}$ in general. $F_{\ell}$ simply describes the distribution of delays through $\ell$ NAND gates, while $S_{\ell}$ is the distribution of the delay through a chain of the same number of gates \emph{conditioned} on the fact that that chain is also the critical path. The lack of conditioning in $F_{\ell}$ could lead to it differing significantly from $S_{\ell}$ for typical or short delays, since a relatively fast chain is less likely to form the critical path of a logic block than a slow one. However, in the slow tail (which is what we care about), $F_{\ell}$ and $S_{\ell}$ converge.

\section{Delays in subthreshold CMOS logic}\label{sec:sm_sub_delay}

In this section, we will develop approximate analytical expressions for the delays through single NAND gates, which will later be used to unravel $F_{\ell}$.

Our approximate solutions are based on series expansions in the small parameter,
\begin{equation}
    \epsilon = \frac{1}{d} = e^{-U_{dd}}
\end{equation}
where $U_{dd}$ is the normalized powering voltage of the logic circuit,
\begin{equation}
    U_{dd} = \frac{V_{dd}}{V_T}
\end{equation}
where $V_T$ is the thermodynamic voltage scale as in ~\ref{eq:thermal_voltage}. In the analysis that follows, we will apply the $U$ shorthand to other voltage scales, via the general pattern,
\begin{equation}
    U_k = \frac{V_k}{V_T}
\end{equation}

We will first demonstrate our expansion technique for the simplest CMOS logic gate, the inverter. Then, we will use it to show that the typical 4-transistor NAND gate has a \emph{slow mode} that leads to poorly defined switching behavior and excess leakage when operated in subthreshold. Finally, we will introduce a new 5-transistor NAND topology that alleviates the flaws of the conventional design and analyze its delay properties in detail.

\subsection{The CMOS Inverter}\label{sec:inverter_delay}

The CMOS inverter (NOT gate) is the simplest to start with because it has only a single input and dynamic degree of freedom. Applying KCL to the traditional 2-transistor inverter design along with the typical exponential subthreshold I-V curves yields,
\begin{equation}\label{eq:not_dyn}
    \frac{d y}{d \tau} = \frac{\alpha_p}{x} \left( y - \frac{y^2}{d}\right) - \alpha_n \frac{x}{d} \left( y - 1 \right)
\end{equation}
where $x$ is the exponential of the normalized input voltage, $x = e^{U_{in}}$, and $y = e^{U_{out}}$. $\alpha_n$ and $\alpha_p$ measure the strengths of the NMOS and PMOS transistors relative to some arbitrary current scale $I_0$,
\begin{equation}
    \alpha_{n/p} = \frac{I_{n/p}}{I_0}
\end{equation}
and the dimensionless time $\tau$ is defined by,
\begin{equation}
    \frac{C V_T}{d I_0} \tau = t
\end{equation}

Eq.~\ref{eq:not_dyn} can be solved exactly, but the resulting expressions are cumbersome and uninformative. Instead, as mentioned previously, we will seek approximate solutions in terms of the small parameter $\epsilon$.

One complication in developing an approximate solution to Eq.~\ref{eq:not_dyn} is that as the output voltage switches from 0 to 1 or 1 to 0, $y$ moves through different scaling regimes. For example, when the input to the NOT gate changes from 1 to 0 and the output must switch from 0 to 1, $y$ will initially be near 1, then transition to near $d$ as the output node charges up. The scale of $y$ can change what terms in Eq.~\ref{eq:not_dyn} dominate the dynamics, leading to different approximate solutions applying at different times.

This time-dependent scaling divides the approximate solutions to Eq.~\ref{eq:not_dyn} into two distinct regimes: an inner regime and an outer regime. The inner regime occurs immediately after the gate input switches and the output voltage begins to move away from the rail. The outer solution kicks in once the output gets sufficiently close to its steady-state value.

Examples clarify the two solution regimes. Let's start with the case that the input to the NOT gate is low. In this case, the output is also initially low ($y \sim 1$), so we develop an expansion for the inner solution $y_{0,0}$,
\begin{equation}\label{eq:not_inner_y}
    y_{0,0} = y_{0,0}^{(0)} + \epsilon y_{0,0}^{(1)} + \dots
\end{equation}

We can generate solutions for the various orders of Eq.~\ref{eq:not_inner_y} via insertion into Eq.~\ref{eq:not_dyn}. The leading-order equation is,
\begin{equation}\label{eq:input_low_inner}
    \frac{d y_{0,0}^{(0)}}{d \tau} = \frac{\alpha_p}{x} y_{0,0}^{(0)}
\end{equation}
so the leading-order solution to the inner dynamics is exponential growth.

The appropriate expansion for the outer solution, when $y \sim d$, $ y_{0,\infty}$ is,
\begin{equation}
    y_{0,\infty} = d \left( y_{0,\infty}^{(0)} + \epsilon y_{0,\infty}^{(1)} + \dots \right)
\end{equation}
and the leading-order dynamics are,
\begin{equation}\label{eq:input_low_outer}
    \frac{d y_{0,\infty}^{(0)}}{d \tau} = \frac{\alpha_p}{x} \left( y_{0,\infty}^{(0)} - \left( y_{0,\infty}^{(0)}\right)^2 \right)
\end{equation}
which has a sigmoidal solution.

In this case, the inner and outer solutions are easy to blend into a single, unified approximate solution because they are compatible. Compatibility in this case refers to the fact that the early-time behavior of the outer solution is exponential with the same rate constant as Eq.~\ref{eq:input_low_inner}. As such, we can write an approximate solution to the input-low switching dynamics $y_0$,
\begin{equation}\label{eq:logistic_growth}
    \frac{y_0}{d} = \frac{K_0 e^{r_0 \tau}}{K_0 d - 1 + e^{r_0 \tau}}
\end{equation}
where $r_0$ is the growth rate common to Eq.~\ref{eq:input_low_inner} and ~\ref{eq:input_low_outer}, and $K_0$ is the logistic capacity parameter that is $1$ to leading order.

\begin{figure}
    \centering
    \includegraphics[width=0.8\linewidth]{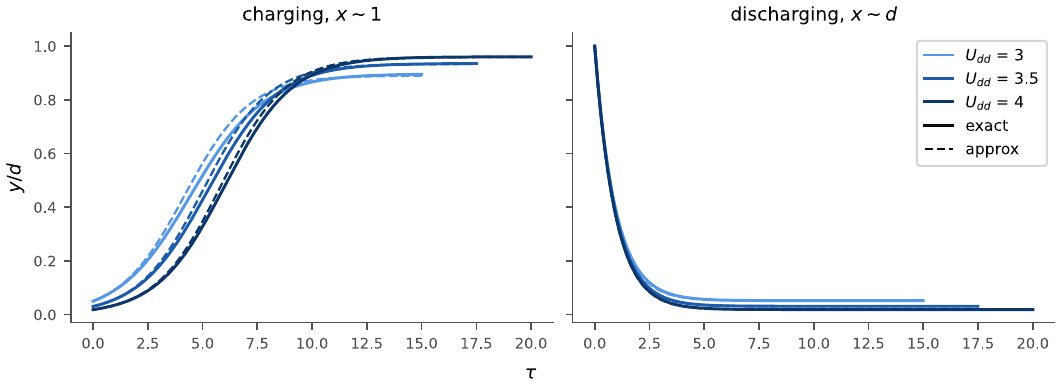}
    \caption{\textbf{The switching dynamics of the NOT gate} Comparing exact numerical solutions of Eq.~\ref{eq:not_dyn} and to the approximate expressions developed in this section.}
    \label{fig:not_dyn}
\end{figure}

Eq.~\ref{eq:logistic_growth} predicts that the output voltage will go all the way to the rail, which means that it predicts no leakage current and therefore misses an important part of the physics of Eq.~\ref{eq:not_dyn}

We can resolve this shortcoming by considering the next-order contribution to the outer solution,
\begin{equation}\label{eq:input_low_outer_next}
    \frac{d y_{0,\infty}^{(1)}}{d \tau} = \frac{\alpha_p}{x}\left( y_{0,\infty}^{(1)} - 2 y_{0,\infty}^{(0)} y_{0,\infty}^{(1)}\right) - \alpha_n x\, y_{0,\infty}^{(0)}
\end{equation}

The full solution to Eq.~\ref{eq:input_low_outer_next} is complicated due to the time dependence of $y_{0,\infty}^{(0)}$; instead of using it in full, we will consider only its correction to the steady-state of Eq.~\ref{eq:logistic_growth},
\begin{equation}
    K_0 = 1 - \frac{1}{d} \frac{x^2 \alpha_n}{\alpha_p}
\end{equation}
Using this value of $K_0$, Fig.~\ref{fig:not_dyn} (a) compares Eq.~\ref{eq:logistic_growth} to exact numerical integration of Eq.~\ref{eq:not_dyn} for a particular set of parameter values and various values of $U_{dd}$. The agreement is quite good, especially as $U_{dd}$ increases.

Working in a very similar way, we can develop an approximate solution for the case where the input is high ($x \sim d$), $y_1$.

In this case, the leading-order solution for the inner dynamics ($y_{1, 0} = d \left(y_{1,0}^{(0)} + \dots \right)$) is the exponential decay,
\begin{equation}\label{eq:input_high_inner}
    \frac{d y_{1,0}^{(0)}}{d \tau} = -\alpha_n \frac{x}{d} y_{1,0}^{(0)}
\end{equation}
and the outer solution ($y_{1, \infty} = y_{1,\infty}^{(0)} + \dots $) also obeys exponential decay with the same rate, but with a nonzero steady-state,
\begin{equation}\label{eq:input_high_outer}
    \frac{d y_{1,\infty}^{(0)}}{d \tau} = -\alpha_n \frac{x}{d} \left( y_{1,\infty}^{(0)} - 1\right)
\end{equation}

As in the input-low case, Eqs.~\ref{eq:input_high_inner} and ~\ref{eq:input_high_outer} are consistent, and can be blended to produce a single approximate solution for $y_1$,
\begin{equation}\label{eq:approx_high}
    \frac{y_1}{d} =  \frac{K_1}{d} + (1 - \frac{K_1}{d}) e^{-r_1 \tau}
\end{equation}
where $r_1$ is the common rate constant and $K_1$ is the steady-state value. Including the next-order correction, $K_1$ is,
\begin{equation}
    K_1 = 1 + \frac{1}{d} \frac{d^2 \alpha_p}{x^2 \alpha_n}
\end{equation}
This blended solution is compared to exact numerical integration in Fig.~\ref{fig:not_dyn} (c).

\subsection{The 4-transistor NAND}\label{sec:4t_nand}

The case of the typical 4-transistor (4T) NAND gate is more complicated than the inverter because it has two dynamic degrees of freedom (see the circuit in Fig.~\ref{fig:nand_5t}, ignoring the orange transistor). Nevertheless, we can apply the same techniques we developed for the inverter to understand its switching dynamics.

Ignoring any capacitive coupling between the dynamic nodes of the gate, the equations of motion for the two degrees of freedom of the NAND gate are,
\begin{align}\label{eq:4t_nand_dyn}
\begin{split}
    \frac{d y_1}{ d \tau} =& \alpha_p^1 \left( \frac{y_1}{x_a} - \frac{y_1^2}{d x_a}\right) + \alpha_p^2 \left( \frac{y_1}{x_b} - \frac{y_1^2}{d x_b}\right) - \alpha_n^1 \frac{x_a}{d} \left( \frac{y_1}{y_2} - 1 \right)\\
    \gamma \frac{d y_2}{d \tau} =& \alpha_n^1 \frac{x_a}{d} \left( 1 - \frac{y_2}{y_1}\right) - \alpha_n^2 \frac{x_b}{d} \left( y_2 - 1 \right)
\end{split}
\end{align}
where $y_1 = e^{U_{out}}$, $y_2$ is the exponential of the secondary output voltage, and $x_a = e^{U_a}$ and $x_b = e^{U_b}$ are the exponentials of the two input voltages. We introduced the dimensionless current parameters,
\begin{equation}
    \alpha_j^k = \frac{I_j^k}{I_0}
\end{equation}
for the same arbitrary current scale $I_0$ as the inverter, and the same dimensionless time variable,
\begin{equation}\label{eq:nand_dimless_time}
    \frac{C V_T}{d I_0} \tau = t
\end{equation}
where $C$ is again the capacitance on the output node. $\gamma$ denotes the relative size of the capacitance on the secondary node compared to $C$.

Three of the four possible inputs to the NAND gate lead to charging of the output,
\begin{equation}\label{eq:nand_charging_config}
    (U_a, U_b) = (0 ,0), (0, U_{dd}), \: \text{and} \: (U_{dd}, 0)
\end{equation}

The first two charging configurations given in Eq.~\ref{eq:nand_charging_config} lead to inverter-like behavior: straightforward logistic dynamics that saturate near the rail due to leakage.

The final configuration in Eq.~\ref{eq:nand_charging_config} is the poorly behaved one. Specifically, This configuration leads to charging of both the output and internal node of the gate. As these nodes charge, NMOS 1 becomes an increasingly weak conductor. Eventually, the internal node is left to "float", essentially disconnected from the rest of the circuit. This floating node moves very slowly towards its steady-state value, a drift that is tracked by the output node due to the coupling through NMOS 1. As such, for this input configuration, the output node approaches its final DC value much more slowly than might be expected. This propagates through all gates that are upstream of the slow NAND, leading to complex switching dynamics and excess leakage currents, both of which are undesirable in a production circuit.

We can use our perturbative solution method to quantify this bad behavior.

First, consider the inner regime,
\begin{align}
\begin{split}
    y_1 \to & u_0^{(0)} + \epsilon u_0^{(1)} + \dots \\
    y_2 \to & v_0^{(0)} + \epsilon v_0^{(1)} + \dots \\
\end{split}
\end{align}

Inserting this expansion into Eq.~\ref{eq:4t_nand_dyn} reveals the leading-order equations,
\begin{align}\label{eq:nand_hard_inner}
    \begin{split}
        \frac{d u_0^{(0)}}{d \tau} =&  \frac{x_a}{d} \alpha_n^1 \left( 1 - \frac{u_0^{(0)}}{v_0^{(0)}}\right) + \frac{\alpha_p^2}{x_b} u_0^{(0)} \\
        \gamma \frac{d v_0^{(0)}}{d \tau} =&\frac{x_a}{d} \alpha_n^1 \left( 1 - \frac{v_0^{(0)}}{u_0^{(0)}}\right)
     \end{split}
\end{align}

These equations make the "drag" imposed on $u_0^{(0)}$ by $v_0^{(0)}$ clear; $u_0^{(0)}$ grows exponentially as long as $v_0^{(0)}$ tracks its movement, but its growth will slow if $v_0^{(0)}$ lags behind.

As $u_0^{(0)}$ and $v_0^{(0)}$ grow, eventually the outer regime will be entered,
\begin{align}
\begin{split}
    y_1 \to & d \left( u_{\infty}^{(0)} + \epsilon u_{\infty}^{(1)} + \dots \right) \\
    y_2 \to & d \left( v_{\infty}^{(0)} + \epsilon v_{\infty}^{(1)} + \dots \right) \\
\end{split}
\end{align}
inserting this expansion into Eq.~\ref{eq:4t_nand_dyn}, the leading order result is,
\begin{align}\label{eq:nand_hard_outer}
\begin{split}
    \frac{d u_{\infty}^{(0)}}{d \tau} =& \frac{\alpha_p^2}{x_b} \left( u_{\infty}^{(0)} - \left( u_{\infty}^{(0)}\right)^2 \right) \\
    \gamma \frac{d v_{\infty}^{(0)}}{d \tau} =& \frac{1}{d} \left( \frac{x_a}{d} \alpha_n^1 \left( 1 - \frac{v_{\infty}^{(0)}}{u_{\infty}^{(0)}}\right) -x_b \alpha_n^2 v_{\infty}^{(0)}\right)
\end{split}
\end{align}

The trouble is revealed in the equation for $v_{\infty}^{(0)}$: it moves $d$ times slower than the output node. $ u_{\infty}^{(0)}$ quickly settles near the rail, while $v_{\infty}^{(0)}$ will slowly (and exponentially) approach some mid-rail DC level. This slow settling affects the behavior of the output node at next order,
\begin{equation}\label{eq:nand_slow_leak}
    \frac{d u_{\infty}^{(1)}}{d \tau} = \alpha_n^1 \frac{x_a}{d} \left( 1 - \frac{u_{\infty}^{(0)}}{v_{\infty}^{(0)}}\right) - \frac{\alpha_p^1 d}{x_a} u_{\infty}^{(0)} \left(u_{\infty}^{(0)} - 1 \right)+ \frac{\alpha_p^2}{x_b} u_{\infty}^{(1)} \left( 1 - 2 u_{\infty}^{(0)}\right)
\end{equation}
Since $v_{\infty}^{(0)}$ also moves $d$ times slower than $u_{\infty}^{(1)}$, it would be reasonable to construct a \emph{quasi-static} solution to Eq.~\ref{eq:nand_slow_leak} in which $u_{\infty}^{(1)}$ stays at its DC value parameterized by $v_{\infty}^{(0)} \left( \tau \right)$. This would lead to logistic dynamics like Eq.~\ref{eq:logistic_growth} with a capacity $K$ that slowly approaches its final value.

The time-dependence in the capacity parameter for this solution is a practical problem because the output of a given NAND gate may drive the inputs of some upstream gate, and it will drive them more weakly if it is not completely settled. A more weakly driven gate may itself settle further from the rails than it should, propagating the effects of the slow gate deeper into a large circuit. This leads to non-exponential settling dynamics of the entire circuit and excess leakage currents, both of which are highly practically undesirable.

\subsection{The 5-transistor NAND}\label{sec:5t_nand}

\begin{figure}
    \centering
    \includegraphics[width=0.4\linewidth]{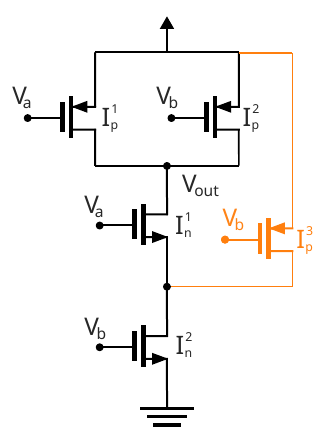}
    \caption{\textbf{A 5-transistor NAND for subthreshold operation.} The standard 4-transistor NAND gate (shown in black) has ill-defined behavior in subthreshold because the internal node floats when $V_{a} \sim V_{dd}$ and $V_b \sim 0$. We propose to fix this by adding an extra PMOS transistor (orange) that pulls the internal node up when $V_b$ is low.}
    \label{fig:nand_5t}
\end{figure}

The slow settling dynamics of the traditional NAND gate in subthreshold can be alleviated by adding an extra PMOS transistor that keeps the internal node from floating. This modified NAND circuit is shown in Fig.~\ref{fig:nand_5t}; the orange device is the extra PMOS that we've added compared to the typical design.

This 5-transistor (5T) NAND gate settles quickly for all possible combinations of inputs; in this section, we will develop approximate relations that govern its delay. These relations follow from the equations of motion for the gate,
\begin{align}
\frac{dy_1}{d\tau} &= \alpha_p^1 \frac{y_1}{x_a}\left(1 - \frac{y_1}{d}\right) + \alpha_p^2 \frac{y_1}{x_b}\left(1 - \frac{y_1}{d}\right) - \alpha_n^1 \frac{x_a}{d}\left(\frac{y_1}{y_2} - 1\right) \nonumber \\
\gamma \frac{dy_2}{d\tau} &= \alpha_n^1 \frac{x_a}{d}\left(1 - \frac{y_2}{y_1}\right) - \alpha_n^2 \frac{x_b}{d}\left(y_2 - 1\right) + \alpha_p^3 \frac{y_2}{x_b}\left(1 - \frac{y_2}{d}\right)
\label{eq:nand_dyn}
\end{align}
where we've used the same notation that was introduced in Sec.~\ref{sec:4t_nand}. Eq.~\ref{eq:nand_dyn} is simply Eq.~\ref{eq:4t_nand_dyn} with an extra term added to the second line that incorporates the effect of PMOS 3.

We will quantify the delay of the gate via its rise-time $\tau_c$, which is the time it takes for the gate to move from its initial voltage to its final voltage $\Delta$ away from its final DC level.

\subsubsection{Charging transitions}

During charging transitions, the NAND gate's PMOS transistors pull its output and internal node up to a voltage near $V_{dd}$ from a voltage near ground.

By employing our boundary layer method, we found that the charging dynamics for our 5-transistor NAND gate are well-represented by the logistic,
\begin{equation}\label{eq:dyn_charging}
\frac{y_1}{d} \approx \frac{K\, \Gamma e^{k \tau}}{K d - \Gamma + \Gamma e^{k \tau}}
\end{equation}
which has the corresponding delay formula,
\begin{equation}\label{eq:rise_charging}
     \tau_c \approx \frac{1}{k}\ln\frac{K d - \Gamma}{\Gamma\left(e^\Delta - 1\right)}
\end{equation}

The parameters of the logistic are different for each of the possible different input configurations that lead to charging, and are summarized in Tab.~\ref{tab:logistic}.

\begin{table}[t]
  \centering
  \renewcommand{\arraystretch}{1.8}
  \begin{tabular}{lccc}
  \toprule
  Input config. & $k$ & $K$ & $\Gamma$ \\
  \midrule
  $V_a \sim 0$, $V_b \sim 0$ & $\dfrac{\alpha_p^1}{x_a} + \dfrac{\alpha_p^2}{x_b}$ & $1$ & $1$ \\
  $V_a \sim 0$, $V_b \sim V_{dd}$ & $\dfrac{\alpha_p^1}{x_a}$ & $1 - \dfrac{1}{d}\,\dfrac{x_a^2 \alpha_n^1}{\alpha_p^1}$ & $1$ \\
  $V_a \sim V_{dd}$, $V_b \sim 0$ & $\dfrac{\alpha_p^2}{x_b}$ & $1 - \dfrac{1}{d^2}\,\dfrac{x_a}{d}\,\dfrac{x_b^3 \alpha_n^1 \alpha_n^2}{\alpha_p^2 \alpha_p^3}$
     & $\left[\dfrac{e^{\gamma_E}(1 + \gamma)^2\, (x_a/d)\, x_b\, \alpha_n^1}{\gamma\,(\alpha_p^2 +
  \alpha_p^3)}\right]^{\frac{\alpha_p^3 - \gamma\alpha_p^2}{\alpha_p^2 + \alpha_p^3}}$ \\
  \bottomrule
  \end{tabular}
  \caption{Parameters of the logistic solution for the three charging transitions.}
  \label{tab:logistic}
  \end{table}

\begin{figure}
    \centering
    \includegraphics[width=\linewidth]{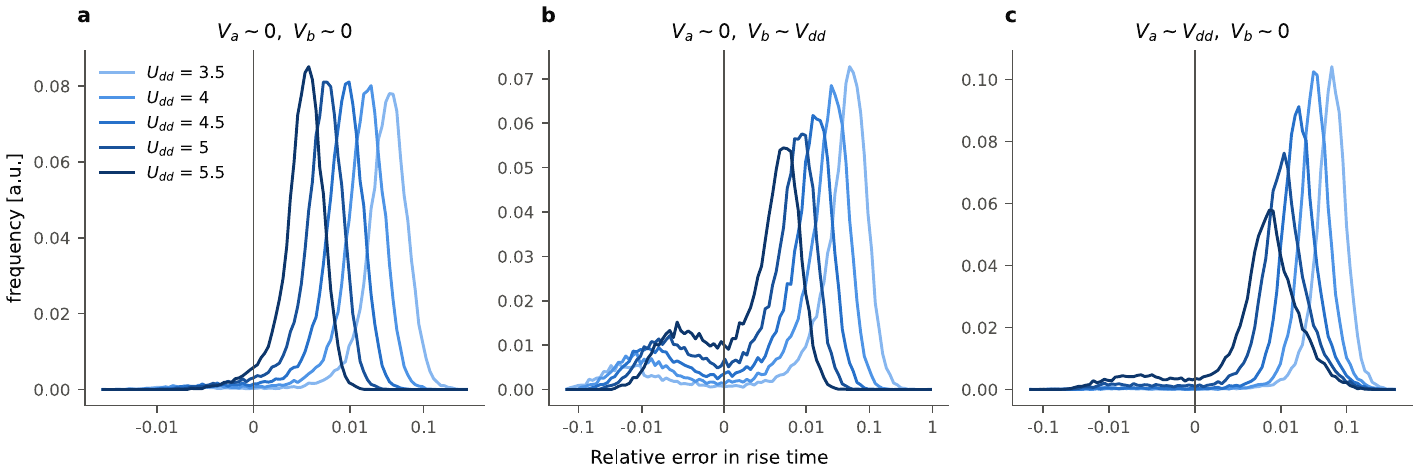}
    \caption{\textbf{Errors in our approximate form of the rise time for the three charging transitions.}
    Each curve shows a distribution comparing Eq.~\ref{eq:rise_charging} to delays calculated via exact integration of Eq.~\ref{eq:nand_dyn} for random values of the transistor parameters sampled from a log-normal distribution with $\sigma = 0.45$. $\gamma = 1$ was used in all cases.}
    \label{fig:charging_delay}
\end{figure}

Fig.~\ref{fig:charging_delay} compares Eq.~\ref{eq:rise_charging} to exact numerical measurements of $\tau_c$ for each of the cases considered in Tab.~\ref{sec:inverter_delay}. Agreement is good within the parameter range of interest in this study. The accuracy of Eq.~\ref{eq:rise_charging} increases as $U_{dd}$
is made larger: this is because each formula is derived in the small $\frac{1}{d}$ limit.

The first two cases in Tab.~\ref{tab:logistic} result from relatively straightforward derivations similar to those performed for the inverter in Sec.~\ref{sec:inverter_delay}. For both sets of inputs, the "inner" dynamics (when $y_1 \sim 1$) are exponential, and the "outer" dynamics (when $y_1 \sim d$) are logistic. The exponential and logistic share exactly the same rate, which leads to overall dynamics that obey Eq.~\ref{eq:dyn_charging} with $\Gamma=1$.

Solving the third case was much more involved, and warrants exposition.

To derive the approximate equations of motion for the inner dynamics in the $V_a \sim V_{dd}$, $V_b \sim 0$ case, we insert the following series expansions for $y_1$ and $y_2$ into Eq.~\ref{eq:nand_dyn},
\begin{align}
    \begin{split}
        y_1 &= u_0^{(0)} + \epsilon\,u_0^{(1)} + \ldots \\
        y_2 &= v_0^{(0)} + \epsilon\,v_0^{(1)} + \ldots \\
    \end{split}
\end{align}
where $\epsilon = 1/d$. The equations of motion for $u_0^{(0)}$ and $v_0^{(0)}$ can then be identified,
\begin{equation}\label{eq:case_3_inner_u}
\frac{du_0^{(0)}}{d\tau} = k_2 u_0^{(0)} - k_1\left(\frac{u_0^{(0)}}{v_0^{(0)}} - 1\right)
\end{equation}
\begin{equation}\label{eq:case_3_inner_v}
    \gamma\frac{dv_0^{(0)}}{d\tau} = k_1\left(1 - \frac{v_0^{(0)}}{u_0^{(0)}}\right) + k_3 v_0^{(0)}
\end{equation}

where we've introduced the rate constants,
\begin{equation}
k_1 = \frac{x_a}{d}\,\alpha_n^1, \qquad k_2 = \frac{\alpha_p^2}{x_b}, \qquad k_3 = \frac{\alpha_p^3}{x_b}.
\end{equation}

Similarly, we can reveal the approximate equations of motion for the outer regime by inserting a different expansion into Eq.~\ref{eq:nand_dyn},
\begin{align}
\begin{split}
    y_1 &= d\,(u_\infty^{(0)} + \epsilon\,u_\infty^{(1)} + \ldots) \\
    y_2 &= d\,(v_\infty^{(0)} + \epsilon\,v_\infty^{(1)} + \ldots) \\
\end{split}
\end{align}
From this, we can identify that the leading-order dynamics in the outer regime are logistic with the rate $k_2$,
\begin{equation}
    \frac{du_\infty^{(0)}}{d\tau} = k_2\,u_\infty^{(0)}\left(1 - u_\infty^{(0)}\right)
\end{equation}

The non-linear coupling between $u_0^{(0)}$ and $v_0^{(0)}$ given in Eqs.~\ref{eq:case_3_inner_u} and ~\ref{eq:case_3_inner_v} is the main challenge to be overcome in developing an approximate solution in the inner limit.

To start, divide Eqs.~\ref{eq:case_3_inner_u} and ~\ref{eq:case_3_inner_v} by $u_0^{(0)}$ and $v_0^{(0)}$ respectively,
\begin{equation}\label{eq:case_3_u_div}
    \frac{1}{\uz{}}\frac{d\uz}{d\tau} = k_2 - k_1\left(\frac{1}{\vz{}} - \frac{1}{\uz{}}\right)
\end{equation}

\begin{equation}\label{eq:case_3_v_div}
    \frac{\gamma}{\vz{}}\frac{d\vz}{d\tau} = k_3 + k_1\left(\frac{1}{\vz{}} - \frac{1}{\uz{}}\right)
\end{equation}

Integrating Eq.~\ref{eq:case_3_u_div} from $0$ to $\tau$,
\begin{equation}\label{eq:u_int}
    \Lambda(\tau) = -k_1\int_0^\tau\left(\frac{1}{\vz{}} - \frac{1}{\uz{}}\right)d\tau'
\end{equation}
where we've defined the new variable,
\begin{equation}
    \Lambda(\tau) \equiv \ln\left(\uz{}\,e^{-k_2\tau}\right)
\end{equation}

If the integral on the RHS of Eq.~\ref{eq:u_int} converges, than the dynamics of $\uz$ will converge to an exponential as $\tau \to \infty$,
\begin{equation}\label{eq:uz_long}
  \uz \approx \Gamma e^{k_2 \tau}
\end{equation}
\begin{equation}
    \ln \Gamma = -k_1\int_0^\infty\left(\frac{1}{\vz{}} - \frac{1}{\uz{}}\right)d\tau = \Lambda \left( \infty\right)
\end{equation}

We can prove that the integral in Eq.~\ref{eq:u_int} indeed converges and identify an approximate value for $\Gamma$ by leveraging an invariant in Eqs.~\ref{eq:case_3_u_div} and ~\ref{eq:case_3_v_div}. Specifically, we can eliminate the coupling in these equations by adding them, and the resulting single equation has the solution,
\begin{equation}\label{eq:case_3_invar}
    \uz{}\,\big(\vz\big)^\gamma = e^{(k_2 + k_3)\tau}
\end{equation}

Using this invariant, we can re-write Eq.~\ref{eq:case_3_u_div} in terms of $\Lambda$ alone,
\begin{equation}\label{eq:L_dyn}
    \frac{d\Lambda}{d\theta} = -\frac{\gamma G}{1+\gamma}\left[e^{-(1 + s/\gamma)\theta}\,e^{\Lambda/\gamma} - e^{-(1 - s)\theta}\,e^{-\Lambda}\right]
\end{equation}
Where we've defined the imbalance parameter $s$,
\begin{equation}
    s = \frac{k_3 - \gamma k_2}{k_2 + k_3}
\end{equation}
the coupling strength $G$,
\begin{equation}
    G = \frac{(1+\gamma)^2}{\gamma}\,\frac{k_1}{k_2 + k_3}
\end{equation}
and the re-scaled time variable $\theta$,
\begin{equation}
    \theta = \frac{k_2 + k_3}{1 + \gamma} \tau
\end{equation}

We can use Eq.~\ref{eq:L_dyn} to prove that $\Lambda$ remains bounded as $\tau \to \infty$, which certifies the long-time behavior of $\uz$ stated in Eq.~\ref{eq:uz_long}. Dropping the negative term from the inside of the brackets and integrating from 0 to $\infty$ yields an upper bound on $\Lambda$,
\begin{equation}
    \Lambda \leq \ln{\left(1 + \frac{\gamma G}{\left( 1 + \gamma\right) \left( 1 - s\right)}\right)}
\end{equation}
Similarly, by dropping the positive term we can arrive at the lower bound,
\begin{equation}
    \Lambda \geq - \gamma \ln{\left(1 + \frac{\gamma G}{\left( 1 + \gamma\right) \left( \gamma + s\right)}\right)}
\end{equation}

To make progress on an approximate value for $\Gamma$, first note that if $s=0$, Eq.~\ref{eq:L_dyn} has the trivial solution $\Lambda =0$. Motivated by this, we develop an approximate solution to Eq.~\ref{eq:L_dyn} by expanding in powers of $s$,
\begin{equation}
    \Lambda = s\,\Lambda_1 + s^2 \Lambda_2 + \ldots
\end{equation}

The leading-order equation is,
\begin{equation}
    \frac{d\Lambda_1}{d\theta} = -G\,e^{-\theta}\left(\Lambda_1 - \theta\right)
\end{equation}

This first-order system has the solution,
\begin{equation}
    \Lambda_1 \left( \infty \right) = \ln{G} + \gamma_E + \int_G^{\infty} \ln{\frac{q}{G}} e^{-q} dq
\end{equation}
where $q=G e^{-\theta}$ and $\gamma_E$ is euler's constant,
\begin{equation}
    \gamma_E = -\int_0^\infty e^{-q}\ln q\,dq \approx 0.577
\end{equation}
Applying integration by parts to the remaining integral,
\begin{equation}\label{eq:l_ibp}
    \int_G^{\infty}\ln\frac{q}{G}\,e^{-q}\,dq
= \Big[-e^{-q}\ln\frac{q}{G}\Big]_g^{\infty} + \int_G^{\infty}\frac{e^{-q}}{q}\,dq
\end{equation}
The first term in Eq.~\ref{eq:l_ibp} is identically zero, and the second is small if $G > 1$,
\begin{equation}
    \int_G^\infty\frac{e^{-q}}{q}\,dq < \frac{1}{G}\int_G^\infty e^{-q}\,dq = \frac{e^{-G}}{G}
\end{equation}
Neglecting the small term entirely, we arrive at,
\begin{equation}\label{eq:C}
    \Gamma \approx \left(e^{\gamma_E}G\right)^s
\end{equation}

So, the inner dynamics approximately converge to the exponential form given in Eq.~\ref{eq:uz_long}, and Eq.~\ref{eq:dyn_charging} blends this exponential with the outer logistic solution. Tab.~\ref{tab:logistic} gives Eq.~\ref{eq:C} in terms of the original circuit parameters. The value of $K$ shown in Tab.~\ref{tab:logistic} for this case was found by solving for the equilibrium of the next-order outer equations, as we did for the inverter in Sec.~\ref{sec:inverter_delay}.

Note that Eq.~\ref{eq:dyn_charging} explicitly ignores the short-time behavior of $y_1$ in this case, for which there is no simple approximate solution. This doesn't matter for calculating delay, since the $\Delta$ threshold is crossed in the outer regime. Our approximate solution for $\Gamma$ encapsulates the effect of this early transient on the outer solution, and therefore the delay of the gate.

\subsubsection{Discharging transitions}

The NAND gate discharges both its output and internal node when both its inputs are near $V_{dd}$.

In this case, the dynamics differ qualitatively depending on the previous state of the internal node. If the internal node starts low, then the output node immediately starts discharging to ground through NMOS 1 as soon as the outputs go high. Alternatively, if the internal node starts near the rails, the output node will be stuck high until the internal node is discharged to ground through NMOS 2.

We developed a single relation that governs the 5-transistor NAND discharge delay $\tau_d$ for both of these different initial conditions,
\begin{equation}\label{eq:discharge_time}
    \tau_d = \tau_w + \tau_f + \tau_a
\end{equation}
Where the wait time $\tau_w$, fall time $\tau_f$, and approach time $\tau_a$ are,
\begin{align}\label{eq:discharge_delay_components}
    \begin{split}
        \tau_w &= \frac{\gamma}{k_4}\ln\frac{y_2(0)}{v^*} \\
        \tau_f &= \lambda_0\left(\Udd - \Delta\right) \\
        \tau_a &= -\lambda_0\ln\left(1 - e^{-\Delta}\right) + \left(\lambda_1 - \lambda_0\right)\ln\left(1 + \frac{\beta\lambda_0}{(\lambda_1 - \lambda_0)\left(e^\Delta - 1\right)}\right) \\
    \end{split}
\end{align}
which depend on the parameters,
\begin{align}
    \begin{split}
        \lambda_0 &= \frac{1}{k_1} + \frac{1}{k_4} \\
        \lambda_1 &= \frac{k_1 + k_4 + \gamma k_1 + \sqrt{(k_1 + k_4 + \gamma k_1)^2 - 4\gamma k_1 k_4}}{2\,k_1 k_4}\\
        \beta &= \frac{\gamma k_1^2}{k_4\,(k_1 + k_4 + \gamma k_1)} \\
        k_4 &= \frac{x_b}{d}\,\alpha_n^2 \\
    \end{split}
\end{align}
where $\lambda_1 > \lambda_0$.

\begin{figure}
    \centering
    \includegraphics[width=0.75\linewidth]{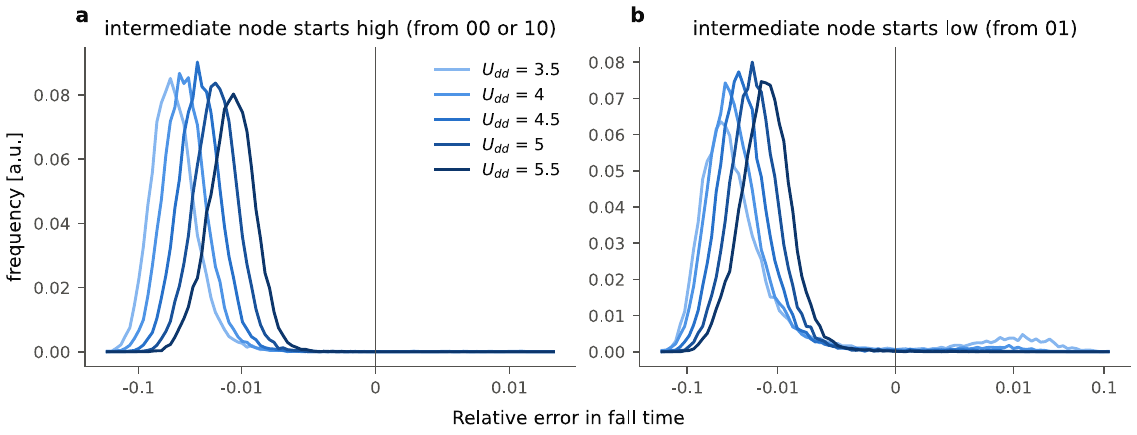}
    \caption{\textbf{Errors in our approximate form of the fall time for the two distinct discharging transitions.}
    Each curve shows a distribution comparing Eq.~\ref{eq:discharge_time} to delays calculated via exact integration of Eq.~\ref{eq:nand_dyn}. The procedure followed mirrors that which was used for Fig.~\ref{fig:charging_delay}.}
    \label{fig:discharging_delay}
\end{figure}

Fig.~\ref{fig:discharging_delay} compares the predictions of Eq.~\ref{eq:discharge_time} to exact integration of Eq.~\ref{eq:nand_dyn}. Our predictions of discharge times are approximately as accurate as our predictions of charging times.

The derivation of Eq.~\ref{eq:discharge_time} proceeds identically to the charging case: we identify distinct regimes of the dynamics corresponding to different scales of the variables $y_1$ and $y_2$, solve for each regime individually, and then blend the results. The inner and outer regimes for each variable in this discharging case are defined by the series,
\begin{equation}
    y_1 = d\left(u_0^{(0)} + \epsilon\,u_0^{(1)} + \ldots\right) \ \ \text{(inner)}, \qquad
y_1 = u_\infty^{(0)} + \epsilon\,u_\infty^{(1)} + \ldots \ \ \text{(outer)}
\end{equation}
\begin{equation}
    y_2 = d\left(v_0^{(0)} + \epsilon\,v_0^{(1)} + \ldots\right) \ \ \text{(inner)}, \qquad
y_2 = v_\infty^{(0)} + \epsilon\,v_\infty^{(1)} + \ldots \ \ \text{(outer)}
\end{equation}

We will begin with the case where the internal node starts high, as this is strictly more complicated than the internal node low case. Once we fully develop this solution, we will produce corrections for the internal-low case, and then perform the blending that produces Eq.~\ref{eq:discharge_time}.

When the internal node starts high, it must be drained to ground before the output node can move. This corresponds to the inner regime for both variables, where the leading order dynamics are,
\begin{align}\label{eq:w_early_sol}
    \begin{split}
        u_0^{(0)} &= 1 \\
        v_0^{(0)} &= e^{-k_4\tau/\gamma} \\
    \end{split}
\end{align}

Once the internal node drains to ground and enters its outer dynamics, $u_0^{(0)}$ starts to follow,
\begin{align}\label{eq:w_mid_sol}
    \begin{split}
        \frac{d\ln u_0^{(0)}}{d\tau} =& -\frac{k_1}{v_\infty^{(0)}}\\
        \gamma\frac{dv_\infty^{(0)}}{d\tau} =& k_1 - k_4\left(v_\infty^{(0)} - 1\right)\\
    \end{split}
\end{align}

In these first two regimes, a reasonable approximate solution for $y_2$ is,
\begin{equation}\label{eq:discharge_y2_mid}
    y_2 \approx v^* + \left(d - v^*\right)e^{-k_4\tau/\gamma},
\end{equation}
where $v^*$ is the DC level that $y_2$ sits at while $y_1$ drains,
\begin{equation}
    v^* = 1 + \frac{k_1}{k_4}
\end{equation}
Since $d \gg v^*$, q.~\ref{eq:discharge_y2_mid} is consistent with both Eq.~\ref{eq:w_early_sol} and Eq.~\ref{eq:w_mid_sol}.

It follows that the dynamics of $y_1$ will approximately follow,
\begin{equation}\label{eq:output_early_mid}
    \ln y_1 \approx \Udd - \frac{k_1}{v^*}\left[\tau - \frac{\gamma}{k_4}\ln\frac{d}{y_2(\tau)}\right]
\end{equation}
As long as $y_2$ discharges exponentially, the term inside of the square brackets is approximately zero, and $y_1$ stays near the rail. As soon as $y_2$ starts to plateau, $y_1$ will start decaying towards ground. Due to this cancellation, Eq.~\ref{eq:output_early_mid} is consistent with both ~\ref{eq:w_early_sol} and ~\ref{eq:w_mid_sol}.

Eq.~\ref{eq:output_early_mid} may be solved for the time $\tau_i$ it will take $y_2$ to reach some intermediate level $y_i$,
\begin{equation}\label{eq:inner_delay}
    \tau_i = \tau_w + \lambda_0\left(\Udd - \ln y_i\right) - \frac{\gamma}{k_4}\ln\left[1 + \varepsilon(\tau_i)\right]
\end{equation}
where $\tau_w$ is as given in Eq.~\ref{eq:discharge_delay_components} and $\varepsilon(\tau_i)$ measures how far $y_2$ is from its plateau at time $\tau_i$,
\begin{equation}
    \varepsilon = (d/v^* - 1)\,e^{-k_4\tau/\gamma}
\end{equation}
As long as $y_i$ is chosen to be far enough from $d$ that $y_2$ has had time to get near its plateau, we may take $\varepsilon \to 0$, leaving,
\begin{equation}\label{eq:inner_approx}
    \tau_i \approx \tau_w + \lambda_0\left(\Udd - \ln y_i\right)
\end{equation}

The situation becomes more complex as the output node begins to approach the ground rail. At this point, both the output and internal nodes have reached their outer regime, where the two degrees of freedom undergo coupled, non-linear dynamics, most naturally presented in terms of the reciprocal variables
\begin{align}\label{eq:recip_dyn}
    \begin{split}
    \frac{d\psi}{d\tau} =& k_1\,\psi\,(\chi - \psi) \\
    \gamma\frac{d\chi}{d\tau} =& \chi\left[k_4(1 - \chi) + k_1(\psi - \chi)\right] \\
    \end{split}
\end{align}
where $\psi = 1/u_\infty^{(0)}$ and $\chi = 1/v_\infty^{(0)}$.

Eq.~\ref{eq:recip_dyn} has two fixed points. The first occurs when both of the outputs reach the ground rail: $\psi=\chi=1$, this fixed point is stable. The other fixed point occurs at $(\psi, \chi) = (0, 1/v^*)$. This fixed point is unstable, and represents the decay away from the previous regime's plateau.

We can re-write Eq.~\ref{eq:recip_dyn} to emphasize the dual fixed-point structure. First, define the effective rate $r$,
\begin{equation}\label{eq:r_def}
    r(\psi) = k_1 \frac{\chi - \psi}{1 - \psi}
\end{equation}
Then, we can re-write the equation for $\psi$ as,
\begin{equation}\label{eq:recip_r_dyn}
    \frac{d\psi}{d\tau} = \psi\,(1 - \psi)\,r(\psi)
\end{equation}
By re-arranging and differentiating \ref{eq:r_def}, we get,
\begin{equation}
    k_1\left(\frac{d\chi}{d\psi} - 1\right) = -r + (1 - \psi)\,\frac{dr}{d\psi}
\end{equation}
Then, we eliminate $d\chi/d\psi$ by using $d\chi/d\psi= \left( d\chi/d\tau\right)\left( d\tau/d\psi\right)$ to arrive at an equation involving $\psi$ and $r$ alone,
\begin{equation}\label{eq:rp}
    \gamma\,\psi\,(1 - \psi)\,\frac{r}{k_1}\,\frac{dr}{d\psi} = \frac{k_1 + k_4}{k_1}\left[\psi + (1 - \psi)\,\frac{r}{k_1}\right]\left(r(0) - r\right) - \gamma\,\psi\,r\left(1 - \frac{r}{k_1}\right)
\end{equation}
where we've identified the solution at $\psi=0$,
\begin{equation}
    r(0) =  \frac{k_1}{v^*} = \frac{1}{\lambda_0}
\end{equation}

Although Eq.~\ref{eq:rp} has no simple exact solution, it reveals a lot about the behavior of $r$. Firstly, the slope of $r$ near the $\psi=0$ fixed point is negative. By inserting $r(\psi) \approx r(0) + \frac{dr}{d\psi}|_{\psi=0} \psi$ into Eq.~\ref{eq:rp} and solving for $\frac{dr}{d\psi}|_{\psi=0}$, we can find,
\begin{equation}\label{eq:neg_slope}
    \frac{1}{r(0)}\frac{dr}{d\psi}|_{\psi=0} = -\beta
\end{equation}
Additionally, $r$ is maximized at $\psi=0$. Eq.~\ref{eq:neg_slope} tells us that $r$ decreases as it leaves $\psi=0$. Suppose that eventually it started coming back up, and that at some later $\psi_1$ it once again reached $r(0)$. In this case, Eq.~\ref{eq:rp} evaluates to,
\begin{equation}\label{eq:r_p1}
    \gamma\,\psi_1\,(1 - \psi_1)\,\frac{k_4}{k_1 + k_4}\,\frac{dr}{d\psi}\bigg|_{\psi_1} = -\gamma\,\psi_1\,\frac{k_1^2\,k_4}{(k_1 + k_4)^2}
\end{equation}
Eq.~\ref{eq:r_p1} implies that $\frac{dr}{d\psi}\bigg|_{\psi_1} < 0$, which is a contradiction. Therefore,
\begin{equation}\label{eq:r_bounded}
    r(\psi) < r(0) \quad \forall \quad 0 < \psi < 1
\end{equation}
Finally, we can evaluate $r$ at $\psi=1$. Inserting $\psi=1$ into Eq.~\ref{eq:rp} yields a quadratic equation for $r$, with only one solution that satisfies Eq.~\ref{eq:r_bounded},
\begin{equation}\label{eq:r1}
    r(1) = \frac{1}{\lambda_1}
\end{equation}

Eq.~\ref{eq:rp} has a solution in terms of a power series in $\psi$ centered at $\psi=0$, with a closed form recursion for the coefficients. We will adopt an approximate solution that attempts to extend the range of validity of this series out closer to $\psi=1$. In particular, we will adopt the [1/1] pade approximation,
\begin{equation}\label{eq:r_pade}
    r(\psi) \approx r(0) \,\frac{1 + \zeta_1\,\psi}{1 + \zeta_2\,\psi}
\end{equation}
where the coefficients $\zeta_1$ and $\zeta_2$ can be determined using Eqs.~\ref{eq:neg_slope} and ~\ref{eq:r1},
\begin{align}
    \begin{split}
        1 + \zeta_1 =& \frac{\beta\lambda_0}{\lambda_1 - \lambda_0} \\
        1 + \zeta_2 =& \frac{\beta\lambda_1}{\lambda_1 - \lambda_0} \\
    \end{split}
\end{align}

The [1/1] pade approximation is a convenient choice for $r$ because it generates a closed form solution for the delays in this regime. In particular, by integrating Eq.~\ref{eq:recip_r_dyn}, we can find,
\begin{equation}\label{eq:tau_integral}
    \tau_o = \int_{\psi_i}^{\psi_f} \frac{d\psi'}{\psi'(1 - \psi')\,r(\psi')}
\end{equation}
where $\tau_o$ is the time it takes for $\psi$ to move from some intermediate value $\psi_i$ to a final value $\psi_f$. Inserting Eq.~\ref{eq:r_pade}, this integral evaluates to,
\begin{equation}\label{eq:outer_delay}
    \tau_o = \lambda_0\ln\frac{\psi_f}{\psi_i} - \lambda_1\ln\frac{1 - \psi_f}{1 - \psi_i} + \left(\lambda_1 - \lambda_0\right)\ln\frac{1 + \zeta_1\,\psi_f}{1 + \zeta_1\,\psi_i}
\end{equation}

Eq.~\ref{eq:discharge_time} is produced by blending the inner and outer delay times (Eq.~\ref{eq:inner_delay} and ~\ref{eq:outer_delay}). Specifically, taking $\psi_i = 1/y_i$, $\psi_f = e^{-\Delta}$ and considering $y_i \gg 1$, Eq.~\ref{eq:outer_delay} becomes,
\begin{equation}\label{eq:outer_approx}
    \tau_o \approx \lambda_0\left(\ln y_i - \Delta\right) - \lambda_1\ln\left(1 - e^{-\Delta}\right) + \left(\lambda_1 - \lambda_0\right)\ln\left(1 + \zeta_1\,e^{-\Delta}\right)
\end{equation}

Adding Eq.~\ref{eq:outer_approx} to Eq.~\ref{eq:inner_approx} results in the total delay formula given in  Eq.~\ref{eq:discharge_time} for the case $y_2(0) = d$. This cancellation happens because the inner and outer regime solutions are compatible.

For the case where $y_2$ starts low and there is no initial wait time. The rest of the derivation proceeds identically; the result is given by Eq.~\ref{eq:discharge_time} with $y_2(0) = 1$.

\section{Delays through multiple NAND gates}\label{sec:sm_chain_delay}

Now, we aim to leverage the delay formulas ~\ref{eq:rise_charging} and ~\ref{eq:discharge_time} to build an approximate form for $F_{\ell}$, the distribution of the total delay through a chain of $\ell$ NAND gates $\tau_{\ell}$.
\begin{equation}
    F_{\ell}(T) = \mathbb{P}\left( \tau_{\ell} \leq T\right)
\end{equation}
In the slow tail, where $F_{\ell}$ and the conditioned distribution of Sec.~\ref{sec:delay_dist} converge, the survival function of a length-$\ell$ critical path is then
\begin{equation}
    S_{\ell}(T) \approx 1 - F_{\ell}(T)
\end{equation}
Since the NAND gate is inverting, the delay through a chain of $\ell$ switching events must be equally divided between charging and discharging transitions,
\begin{equation}\label{eq:tau_ell}
    \tau_{\ell} = \sum_{i = 1}^{\ell/2} \tau_{\uparrow}^{(i)} + \sum_{i = 1}^{\ell/2} \tau_{\downarrow}^{(i)}
\end{equation}
where $\tau_{\uparrow}$ and $\tau_{\downarrow}$ are the delays associated with charging and discharging events respectively. Moreover, in the spirit of the coarse-graining of Sec.~\ref{sec:delay_dist}, we may assume that the statistics of individual events are independent of their place in the chain. Then, we drop the superscript $i$ and write,
\begin{equation}\label{eq:rise_fall_delay}
    \mathbb{P} \left( \tau_{\uparrow / \downarrow} > T\right) = \sum_{e \in \mathcal{E_{\uparrow / \downarrow}}} w_e \: \mathbb{P}\left(\tau_{\uparrow / \downarrow} > T | \text{e happens}\right)
\end{equation}
 where $w_e$ is the probability that a given event happens,
 \begin{equation}
     w_e = \mathbb{P}\left(\text{switching event e happens}\right)
 \end{equation}

The conditional distribution in Eq.~\ref{eq:rise_fall_delay} is implicitly defined by the delay formulas we computed in Sec.~\ref{sec:5t_nand} (Eqs.~\ref{eq:rise_charging} and ~\ref{eq:discharge_time}) along with a specific model of how process variation effects transistors. In the subthreshold regime that we consider here, process variations are very well-modeled by log-normal deviations in the current parameters $I_{n/p}^k$,
\begin{equation}\label{eq:pv_def}
    \ln{I_{n/p}^k} \sim \mathcal{N} \left( \mu_{n/p}^k, \left(\sigma_{n/p}^k\right)^2\right)
\end{equation}
where $\mu_{n/p}^k$ sets the median conductivity of the $k^{\text{th}}$ transistor, and $\sigma_{n/p}^k$ sets the variability. In this work, we assume the variation strength is roughly the same for every transistor in the circuit,
\begin{equation}
    \sigma_{n/p}^k = \sigma
\end{equation}
we also assume that every NMOS and PMOS device has the same mean parameter,
\begin{equation}
    \mu_{n/p}^k = \mu_{n/p}
\end{equation}

$F_{\ell}$ has no analytical form; remarkably, in this section, we show that a good approximation can be constructed via cumulant matching. Specifically, by matching the first three cumulants of $\tau_{\ell}$ to a \emph{shifted log-normal} distribution, we find,
\begin{equation}\label{eq:f_ell_approx}
    F_{\ell}(T) \approx \Phi\!\left(\frac{\ln(1 + 2\eta_\ell z)}{2\eta_\ell} + \eta_\ell\right)
\end{equation}
where $\Phi \left( \cdot \right)$ is the standard normal CDF, and $z$ is the standardized time variable with reference to a mean $m_{\ell}$ and a standard deviation $s_{\ell}$,
\begin{equation}
    z = \frac{T - m_{\ell}}{s_{\ell}}
\end{equation}
the parameter $\eta_{\ell}$ models the skewness of the distribution: Eq.~\ref{eq:f_ell_approx} assumes it is small. Consistently, we can expand the argument of the log and approximately invert Eq.~\ref{eq:f_ell_approx},
\begin{equation}\label{eq:tq_approx}
    \begin{gathered}
        F_{\ell}(T_q) = q \\
        T_q \approx m_\ell + z_q\,s_\ell + \eta_\ell s_\ell\left(z_q^2 - 1\right) \\
        z_q = \Phi^{-1}(q)
    \end{gathered}
\end{equation}

\begin{figure}
    \centering
    \includegraphics[width=\linewidth]{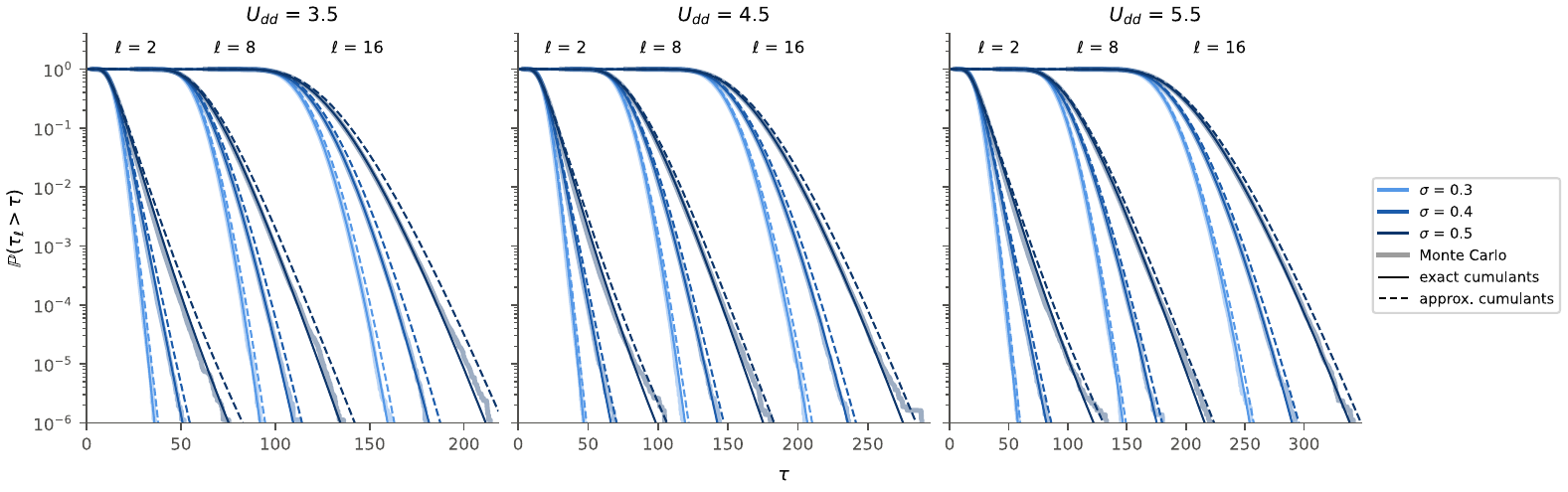}
    \caption{\textbf{The accuracy of the moment matching approximation for estimating the distribution of $\tau_{\ell]}$.}
    Comparing Eq.~\ref{eq:f_ell_approx}, evaluated using both exact cumulants and approximate cumulants (Eqs.~\ref{eq:m_ell_approx} - ~\ref{eq:eta_ell_approx}, to the exact distribution of $\tau_{\ell}$. The exact distribution was computed via a monte-carlo approach in which the delay formulas were used to repeatedly evaluate Eq.~\ref{eq:tau_ell} under different process variation realizations.}
    \label{fig:approx_dist}
\end{figure}

The parameters $m_{\ell}$, $s_{\ell}$, and $\eta_{\ell}$ are functions of the first 3 cumulants of $\tau_{\ell}$. We found approximate expressions for them that work well in practice. Specifically,
\begin{equation}\label{eq:m_ell_approx}
    m_\ell = \ell\left[T_0\,m - r\right]
\end{equation}
\begin{equation}\label{eq:s_ell_approx}
    s_\ell = \sqrt{\ell}\;T_0\sqrt{s_{in}^2 + \epsilon_\sigma\,s_{pv}^2}
\end{equation}
\begin{equation}\label{eq:eta_ell_approx}
    \eta_\ell = \frac{\eta}{\sqrt{\ell}}
\end{equation}
\begin{equation}
    \eta = \frac{k_{in} + \epsilon_\sigma^2\,k_{pv} \left[\epsilon_{\sigma} \right]}{6\left(s_{in}^2 + \epsilon_\sigma\,s_{pv}^2\right)^{3/2}}
\end{equation}
where we've defined the timescale,
\begin{equation}
    T_0 = U_{dd} \exp{\left(-\frac{\mu_n + \mu_p}{2} + \frac{\sigma^2}{2}\right)}
\end{equation}
and the variation strength parameter,
\begin{equation}
    \epsilon_{\sigma} = e^{\sigma^2} - 1
\end{equation}
$m$ and $r$ are order $1$ factors that depend on the geometry of the circuit (the $\mu_k$ and $\gamma$) that do not depend strongly on $U_{dd}$ or $\sigma$. Fig.~\ref{fig:approx_dist} compares Eq.~\ref{eq:f_ell_approx} to the exact distribution of $\tau_{\ell}$.

$s_{in}$ and $s_{pv}$ are also geometric parameters that reflect the independent contributions of the random events and process variations on the width of the delay distribution. Specifically, $s_{in}$ comes from the random mixture over events given by Eq.~\ref{eq:rise_fall_delay}, while $s_{pv}$ comes from the randomization of the transistor parameters specified by ~\ref{eq:pv_def}. As $\epsilon_{\sigma}$ grows, the contributions of process variations get larger and larger, while the contributions of input randomness stay fixed. For a sufficiently large $\sigma$, the contribution of inputs could be ignored entirely without much error. This is the essence of the coarse-graining approximation we made in Sec.~\ref{sec:delay_dist}. A similar structure is seen in the expression for the skew given in Eq.~\ref{eq:eta_ell_approx}. However, in this case, $k_{pv}$ scales with $\sigma$: the quadratic scaling indicated in Eq.~\ref{eq:eta_ell_approx} describes the dominant behavior for practically relevant values of $\sigma$.

The $1\sqrt{\ell}$ scaling in Eq.~\ref{eq:eta_ell_approx} is responsible for the smallness of $\eta_{\ell}$ that was leveraged in the derivation of Eqs.~\ref{eq:f_ell_approx} and ~\ref{eq:tq_approx}. This smallness broadly reflects the central limit theorem: Eq.~\ref{eq:tau_ell} adds up many independent delays, and its distribution should become more gaussian as the number of delays added increases.

\begin{figure}
    \centering
    \includegraphics[width=\linewidth]{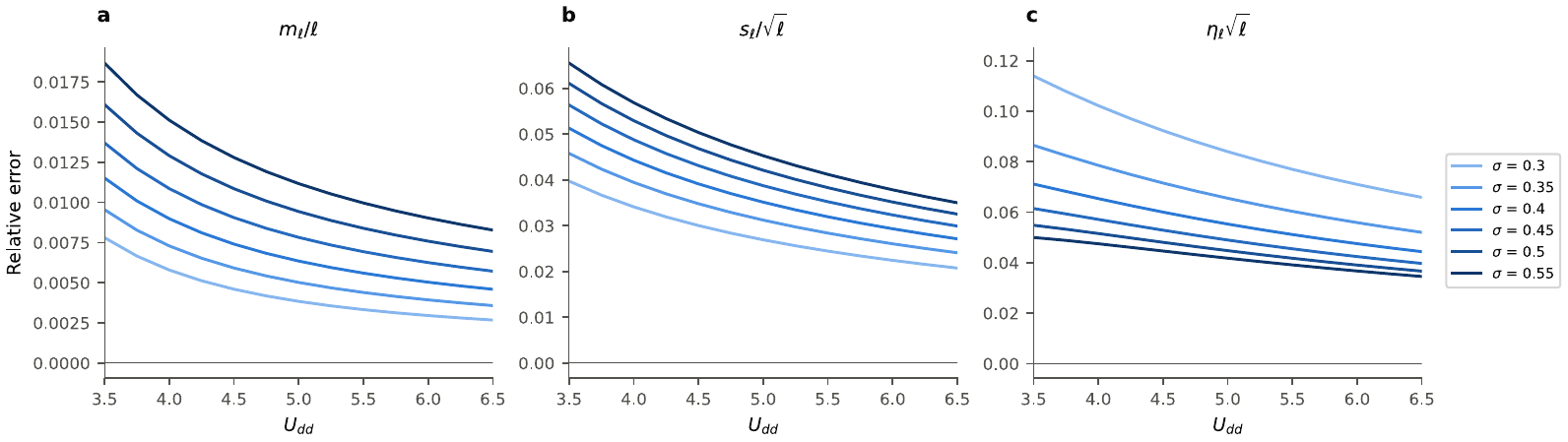}
    \caption{\textbf{Errors in our approximate forms for the cumulants.}
    Each curve compares Eqs.~\ref{eq:m_ell_approx}-~\ref{eq:eta_ell_approx} to exact numerical calculation of the cumulants. Agreement is good for the $U_{dd}$ values that are relevant to this study. The cumulants were computed using $\gamma=1$ and $\mu = -\ln{0.7}$.}
    \label{fig:approx_cumulants}
\end{figure}

Fig.~\ref{fig:approx_cumulants} shows how well Eqs.~\ref{eq:m_ell_approx}-~\ref{eq:eta_ell_approx} compare against exact numerical computation of $m_{\ell}$, $s_{\ell}$ and $\eta_{\ell}$. Agreement is within a few percent for the $U_{dd}$ values that are relevant to this study.

We will now show in detail how Eq.~\ref{eq:f_ell_approx} was derived, and develop specific formulas that give the geometric parameters in Eqs.~\ref{eq:m_ell_approx} - ~\ref{eq:eta_ell_approx} in terms of circuit-level quantities. We will start by introducing the cumulant matching framework, and then develop approximate forms for the cumulants of $\tau_{\ell}$ that lead to the simplified formulas given here.

\subsection{An approximate delay distribution via cumulant matching}

The first three \emph{cumulants} of some random variable $X$ are given by,
\begin{align}\label{eq:cumulant_def}
    \begin{split}
        \kappa_1[X] =& \E[X] \\
        \kappa_2[X] =& \E\left[(X - \kappa_1[X])^2\right]\\
        \kappa_3[X] =& \E\left[(X - \kappa_1[X])^3\right] \\
    \end{split}
\end{align}
where $\E \left[ \cdot \right]$ indicates the expected value. The skewness is defined as,
\begin{equation}
    g[X] = \frac{\kappa_3[X]}{\kappa_2[X]^{3/2}}
\end{equation}

A shifted-log normal (SLN) random variable $Y$ is defined as,
\begin{equation}
    Y = c + e^{\nu + \omega Z}
\end{equation}
where $Z$ is a standard normal random variable, and $c$, $\nu$, and $\omega$ are the parameters of the SLN distribution. A SLN random variable has the CDF,
\begin{equation}\label{eq:sln_cdf}
    \mathbb{P}(Y \le y) = \Phi\!\left(\frac{1}{\omega}\ln\frac{y - c}{e^\nu}\right)
\end{equation}
and the first three cumulants,
\begin{align}\label{eq:sln_cumulants}
    \begin{split}
        \kappa_1[Y] &= c + e^{\nu + \omega^2/2}, \\
        \kappa_2[Y] &= e^{2\nu + \omega^2}\left(e^{\omega^2} - 1\right), \\
        g[Y] &= \left(e^{\omega^2} + 2\right)\sqrt{e^{\omega^2} - 1}
    \end{split}
\end{align}

We approximate the distribution of $\tau_{\ell}$ via a SLN with the same cumulants. Specifically, we compute $\kappa_{1/2} \left[ \tau_{\ell}\right]$ and $g \left[ \tau_{\ell} \right]$, and then use the formulas in ~\ref{eq:sln_cumulants} to compute the parameters of a SLN distribution that match them,
\begin{align}\label{eq:cumulant_match}
\begin{split}
    \kappa_k \left[ \tau_{\ell}\right] =& \kappa_k \left[Y\right] \\
    g \left[ \tau_{\ell}\right] =& g \left[Y\right] \\
\end{split}
\end{align}
We start by solving the equation relating the $g$ values for $\omega$, then use the $\kappa_2$ equation to compute $\nu$, and finally use the $\kappa_1$ equation to compute $c$.

Eq.~\ref{eq:tau_ell} may be used to write the cumulants of $\tau_{\ell}$ in terms of the cumulants of $\tau_{\uparrow/\downarrow}$. In particular, since the cumulants of sums of independent variables add,
\begin{equation}\label{eq:chain_cum}
    \kappa_k \left[ \tau_{\ell}\right] = \frac{\ell}{2} \left( \kappa_k \left[ \tau_{\uparrow}\right] + \kappa_k \left[ \tau_{\downarrow}\right]\right)
\end{equation}
$\tau_{\uparrow/\downarrow}$ are mixtures of the underlying charging/discharging events with fixed weights (Eq.~\ref{eq:rise_fall_delay}. As such, we can relate the cumulants of $\tau_{\uparrow/\downarrow}$ to the underlying event cumulants,
\begin{align}\label{eq:event_cumulants_exact}
    \begin{split}
        \kappa_1[\tau_{\uparrow/\downarrow}] &= \sum_{e \in \mathcal{E}_{\uparrow/\downarrow}} w_e\,\kappa_1[\tau_e], \\
\kappa_2[\tau_{\uparrow/\downarrow}] &= \sum_{e \in \mathcal{E}_{\uparrow/\downarrow}} w_e\,\kappa_2[\tau_e] \;+\; \sum_{e \in \mathcal{E}_{\uparrow/\downarrow}} w_e\left(\kappa_1[\tau_e] - \kappa_1[\tau_{\uparrow/\downarrow}]\right)^2, \\
\kappa_3[\tau_{\uparrow/\downarrow}] &= \sum_{e \in \mathcal{E}_{\uparrow/\downarrow}} w_e\,\kappa_3[\tau_e] \;+\; 3\sum_{e \in \mathcal{E}_{\uparrow/\downarrow}} w_e\left(\kappa_1[\tau_e] - \kappa_1[\tau_{\uparrow/\downarrow}]\right)\kappa_2[\tau_e] \;+\; \sum_{e \in \mathcal{E}_{\uparrow/\downarrow}} w_e\left(\kappa_1[\tau_e] - \kappa_1[\tau_{\uparrow/\downarrow}]\right)^3
    \end{split}
\end{align}
The values of $w_e$ are determined by the assumption that the inputs to the gate are drawn from a uniform distribution. Specifically, $\mathcal{E}_{\uparrow}$ has three events corresponding to each of the different possible input configurations that leads to charging, which are equally probable.  $\mathcal{E}_{\downarrow}$ has two events, one for when the internal node starts high and one for when it starts low. Two of the three possible inputs to the gate will leave the internal node high, so this event is assigned probability $2/3$ while the other is assigned probability $1/3$.

The event cumulants $\kappa_k \left[ \tau_e\right]$ that show up in Eq.~\ref{eq:event_cumulants_exact} are computable exactly by applying the definitions in ~\ref{eq:cumulant_def} to the delay formulas given in Eqs.~\ref{eq:rise_charging} and ~\ref{eq:discharge_time} under the process variation distribution specified by Eq.~\ref{eq:pv_def}. As such, the derivations in this section specify a complete procedure for constructing a SLN approximation to the distribution of $\tau_{\ell}$.

The cumulants of $\tau_{\ell}$ are connected to Eq.~\ref{eq:f_ell_approx} via the shorthand,
\begin{align}\label{eq:param_def}
\begin{split}
    m_\ell =& \kappa_1[\tau_\ell]\\
    s_\ell^2 =& \kappa_2[\tau_\ell] \\
    \eta_\ell =& \frac{g_\ell}{6} = \frac{\kappa_3[\tau_\ell]}{6\left(\kappa_2[\tau_\ell]\right)^{3/2}}\\
\end{split}
\end{align}
When the cumulants are matched (Eq.~\ref{eq:cumulant_match}), in the small $\eta_\ell$ limit, Eq.~\ref{eq:sln_cdf} reduces to Eq.~\ref{eq:f_ell_approx}.

\subsection{An approximate form for the cumulants}\label{sec:sm_cumulants}

Eqs.~\ref{eq:m_ell_approx} - ~\ref{eq:eta_ell_approx} are the result of developing an approximate solution to the cumulant matching procedure developed in the previous section. The backbone of this approximation is an expansion in powers of $U_{dd}$. In particular, from Eqs.~\ref{eq:rise_charging} and ~\ref{eq:discharge_time} we can see that we can always write the gate delay time in the form,
\begin{equation}
    \tau_e = U_{dd} a_e  + r_e
\end{equation}
where $r_e$ depends on $U_{dd}$ only through sub-leading terms that are proportionate to $e^{-U_{dd}}$. Then, defining,
\begin{align}\label{eq:a_b_split}
\begin{split}
    a_e =& \kappa_1 \left[a_e\right] + \delta a_e \\
    r_e =& \kappa_1 \left[r_e\right] + \delta r_e \\
\end{split}
\end{align}
Using the definition of the cumulant (Eq.~\ref{eq:cumulant_def}) we can find,
\begin{align}\label{eq:tau_e_a_b}
\begin{split}
    \kappa_1[\tau_e] &= \Udd\,\kappa_1[a_e] + \kappa_1[r_e], \\
    \kappa_2[\tau_e] &= \Udd^2\,\kappa_2[a_e] + 2\Udd\,\E[\delta a_e\delta r_e] + \kappa_2[r_e], \\
    \kappa_3[\tau_e] &= \Udd^3\,\kappa_3[a_e] + 3\Udd^2\,\E[(\delta a_e)^2\delta r_e] + 3\Udd\,\E[\delta a_e(\delta r_e)^2] + \kappa_3[r_e]
\end{split}
\end{align}

Eq.~\ref{eq:tau_e_a_b} tells us that the terms to do with $a_e$ alone should dominate the cumulants because they scale the strongest with $U_{dd}$. This motivates the approximation,
\begin{align}\label{eq:event_cum_approx}
    \begin{split}
        \kappa_1[\tau_e] \approx & \Udd\,\kappa_1[a_e] + r_e^0 \\
        \kappa_2[\tau_e] \approx  & \Udd^2\,\kappa_2[a_e] \\
        \kappa_3[\tau_e] \approx &  \Udd^3\,\kappa_3[a_e] \\
    \end{split}
\end{align}
where $r_e^0$ is simply the $r$-term of an event evaluated at the median transistor strengths, $I_j^k = e^\mu_j$. We keep the next order correction in $\kappa_1$ because it is straightforward to compute and anchors the resulting SLN distribution closer to the exact median. For consistency, we drop terms in the expressions for $r_e^0$ that are proportionate to $e^{-U_{dd}}$, since these are beyond the accuracy of the leading order approximation we've already made.

We can push the approximate formulas for the event cumulants (Eq.~\ref{eq:event_cum_approx}) through the mixture formula (Eq.~\ref{eq:event_cumulants_exact} to determine the cumulants of $\tau_{\uparrow/\downarrow}$. This formula also generates terms that scale with various powers of $U_{dd}$; again, we keep only the leading order ones and the remainder contribution to the first cumulant. This results in,
\begin{align}\label{eq:rise_cum}
    \begin{split}
        \kappa_1[\tau_{\uparrow/\downarrow}] &\approx \Udd \sum_{e \in \mathcal{E}_{\uparrow/\downarrow}} w_e\,\kappa_1[a_e] \;+\; \sum_{e \in \mathcal{E}_{\uparrow/\downarrow}} w_e\, r_e^0, \\
        \kappa_2[\tau_{\uparrow/\downarrow}] &\approx \Udd^2\left[\sum_{e \in \mathcal{E}_{\uparrow/\downarrow}} w_e\,\kappa_2[a_e] + \sum_{e \in \mathcal{E}_{\uparrow/\downarrow}} w_e\left(\kappa_1[a_e] - \bar a\right)^2\right], \\
        \kappa_3[\tau_{\uparrow/\downarrow}] &\approx \Udd^3\left[\sum_{e \in \mathcal{E}_{\uparrow/\downarrow}} w_e\,\kappa_3[a_e] + 3\sum_{e \in \mathcal{E}_{\uparrow/\downarrow}} w_e\left(\kappa_1[a_e] - \bar a\right)\kappa_2[a_e] + \sum_{e \in \mathcal{E}_{\uparrow/\downarrow}} w_e\left(\kappa_1[a_e] - \bar a\right)^3\right]
    \end{split}
\end{align}
where $\overline{a}$ is,
\begin{equation}
    \bar a = \sum_{e \in \mathcal{E}_{\uparrow/\downarrow}} w_e\,\kappa_1[a_e]
\end{equation}

The individual event cumulants and remainder terms are straightforward to calculate from the delay formulas. The results of this are summarized in Tab.~\ref{tab:event_cum}.

\begin{table}[t]
\centering
\small
\renewcommand{\arraystretch}{2.1}
\setlength{\tabcolsep}{6.5pt}
\begin{tabular}{cll cccc}
\toprule
stage & event & $a_e$ & $\kappa_1[a_e]$ & $\kappa_2[a_e]$ & $\kappa_3[a_e]$ & $r_e^0$ \\
\midrule
\multirow{3}{*}{$\uparrow$} & {\renewcommand{\arraystretch}{1.1}$\begin{array}{@{}l@{}} V_a \sim 0 \\ V_b \sim 0 \end{array}$} & $\dfrac{1}{\alpha_p^1 + \alpha_p^2}$ & $\varphi\,u_p$ & $\varphi^2 u_p^2\,\dfrac{\epsilon_\sigma}{2}$ & $\varphi^3 u_p^3\left(\dfrac{\epsilon_\sigma}{2}\right)^2\left(\dfrac{\epsilon_\sigma}{2} + 3\right)$ & $-\dfrac{\ln(e^{\Delta} - 1)}{2e^{\mu_p}}$ \\[8pt]
 & {\renewcommand{\arraystretch}{1.1}$\begin{array}{@{}l@{}} V_a \sim 0 \\ V_b \sim V_{dd} \end{array}$} & $\dfrac{1}{\alpha_p^1}$ & $u_p$ & $u_p^2\,\epsilon_\sigma$ & $u_p^3\,\epsilon_\sigma^2(\epsilon_\sigma + 3)$ & $-\dfrac{\ln(e^{\Delta} - 1)}{e^{\mu_p}}$ \\[8pt]
 & {\renewcommand{\arraystretch}{1.1}$\begin{array}{@{}l@{}} V_a \sim V_{dd} \\ V_b \sim 0 \end{array}$} & $\dfrac{1}{\alpha_p^2}$ & $u_p$ & $u_p^2\,\epsilon_\sigma$ & $u_p^3\,\epsilon_\sigma^2(\epsilon_\sigma + 3)$ & $-\dfrac{\ln(e^{\Delta} - 1) + \ln \Gamma_0}{e^{\mu_p}}$ \\
\midrule
\multirow{2}{*}{$\downarrow$} & {\renewcommand{\arraystretch}{1.1}\begin{tabular}{@{}l@{}}internal\\low\end{tabular}} & $\dfrac{1}{\alpha_n^1} + \dfrac{1}{\alpha_n^2}$ & $2u_n$ & $2u_n^2\,\epsilon_\sigma$ & $2u_n^3\,\epsilon_\sigma^2(\epsilon_\sigma + 3)$ & $r_\downarrow$ \\[8pt]
 & {\renewcommand{\arraystretch}{1.1}\begin{tabular}{@{}l@{}}internal\\high\end{tabular}} & $\dfrac{1}{\alpha_n^1} + \dfrac{1 + \gamma}{\alpha_n^2}$ & $(2 + \gamma)\,u_n$ & $\left[1 + (1+\gamma)^2\right]u_n^2\,\epsilon_\sigma$ & $\left[1 + (1+\gamma)^3\right]u_n^3\,\epsilon_\sigma^2(\epsilon_\sigma + 3)$ & $r_\downarrow$ \\
\bottomrule
\end{tabular}
\caption{}
\label{tab:event_cum}
\end{table}

Tab.~\ref{tab:event_cum} relies on a few new short-hands,
\begin{equation}
    u_{n/p} = \exp{\left( -\mu_{n/p} + \frac{\sigma^2}{2}\right)}
\end{equation}
\begin{equation}
    \varphi = \frac{1}{4} \left( 1 + e^{-\sigma^2}\right)
\end{equation}

$\Gamma_0$ is simply Eq.~\ref{eq:C} evaluated at the median device strengths,
\begin{equation}
    \Gamma_0 = \left[\frac{e^{\gamma_E}(1 + \gamma)^2\, e^{\mu}}{2\gamma}\right]^{\frac{1 - \gamma}{2}}
\end{equation}
and $r_{\downarrow}$ is the remainder term associated with both discharging events,
\begin{equation}\label{eq:r_down}
    r_\downarrow = e^{-\mu_n}\left[-\gamma\ln 2 - 2\ln\left(e^{\Delta} - 1\right) + \frac{\gamma - 2 + \sqrt{4 + \gamma^2}}{2}\,\ln\!\left(1 + \frac{2 - \gamma + \sqrt{4 + \gamma^2}}{(2 + \gamma)\left(e^{\Delta} - 1\right)}\right)\right]
\end{equation}
The remainder for the discharging events does not depend on the initial state of the internal node because the dynamics near the final rail are identical for both possible configurations.

For all but the first case in Tab.~\ref{tab:event_cum}, the $\kappa_k \left[ a_e\right]$ can be computed analytically using log-normal random variable identities. In the first case, we used the Fenton-Wilkinson method to approximate the cumulants of the sum of two log-normal random variables, which have no exact form.

The results in Tab.~\ref{tab:event_cum} can be combined with Eq.~\ref{eq:rise_cum} and Eq.~\ref{eq:chain_cum} to produce approximate forms for the parameters of the SLN distribution (Eq.~\ref{eq:param_def}). These are Eqs.~\ref{eq:m_ell_approx}-~\ref{eq:eta_ell_approx}. The constants in $m_{\ell}$ have the form,
\begin{equation}
    m = \frac{\sqrt{2(2 + \varphi)(3 + \gamma)}}{3}\;\cosh\frac{\mu - \mu^*}{2}
\end{equation}
where,
\begin{equation}
    \mu = \mu_n - \mu_p
\end{equation}
and $\mu^*$ is the ratio of median NMOS and PMOS strengths that minimizes the typical delay through the chain,
\begin{equation}
    \mu^* = \ln\frac{2(3 + \gamma)}{2 + \varphi}
\end{equation}
the remainder contribution to $m_{\ell}$ breaks down into two parts,
\begin{equation}
    r = -\frac{1}{2}\left(r_\uparrow + r_\downarrow\right)
\end{equation}
where $r_\downarrow$ is defined in Eq.~\ref{eq:r_down}, and $r_{\uparrow}$ is the contribution to the remainder from the charging transitions,
\begin{equation}
    r_\uparrow = -\frac{\tfrac52\ln\left(e^{\Delta} - 1\right) + \ln \Gamma_0}{3\,e^{\mu_p}}
\end{equation}
The two constants in $s_{\ell}$ that indicate the separate contributions of inputs and process variation to the width of the distribution are,
\begin{align}
    \begin{split}
        s_{in}^2 =& \frac{1}{9}\left[(1 - \varphi)^2\,e^{\mu} + \gamma^2 e^{-\mu}\right] \\
        s_{pv}^2 =& \frac{1}{6}\left[\left(2 + \frac{\varphi^2}{2}\right)e^{\mu} + 2\left(2 + (1 + \gamma)^2\right)e^{-\mu}\right] \\
    \end{split}
\end{align}
similarly, the two contributions to the skew parameter are,
\begin{align}
    \begin{split}
        k_{in} &= -\frac{(1 - \varphi)^3\,e^{3\mu/2} + \gamma^3\,e^{-3\mu/2}}{27} \\
        k_{pv} &= \frac{1}{6}\left[\frac{(1 - \varphi)(2 - \varphi^2)\,e^{3\mu/2} + 2\gamma^2(2 + \gamma)\,e^{-3\mu/2}}{\epsilon_\sigma} + 3\left(2 + \frac{\varphi^3}{4}\right)e^{3\mu/2} + 3\left(4 + 2(1 + \gamma)^3\right)e^{-3\mu/2}\right. \\
&\qquad\left. +\;\epsilon_\sigma\left(\left(2 + \frac{\varphi^3}{8}\right)e^{3\mu/2} + \left(4 + 2(1 + \gamma)^3\right)e^{-3\mu/2}\right)\right]
    \end{split}
\end{align}

\section{An analytical tail law}\label{sec:sm_tail_law}

In this section, we will justify Eq.~\ref{eq:uncond}, and extend it to circuits in which many long paths may compete for criticality.

\subsection{Thin circuits}

In a thin circuit, any given set of inputs sets at most one chain of length $\ell$ in motion. If this chain is set in motion, it will almost certainly also be the critical path, since it is unlikely that a shorter chain would be slower (this is the same reasoning that let us drop the $\epsilon_{\ell'}$ in Sec.~\ref{sec:sm_crit_path}). As a result, conditioning on the chain being critical has little effect on its delay distribution in the tail, and
\begin{equation}
    S_{\ell}(T) \approx 1 - F_{\ell}(T)
\end{equation}
Here, $\pi_{\ell}$ takes on the meaning given in the main text: the probability that the inputs to the circuit set a chain of length $\ell$ in motion.

\begin{figure}
    \centering
    \includegraphics[width=\linewidth]{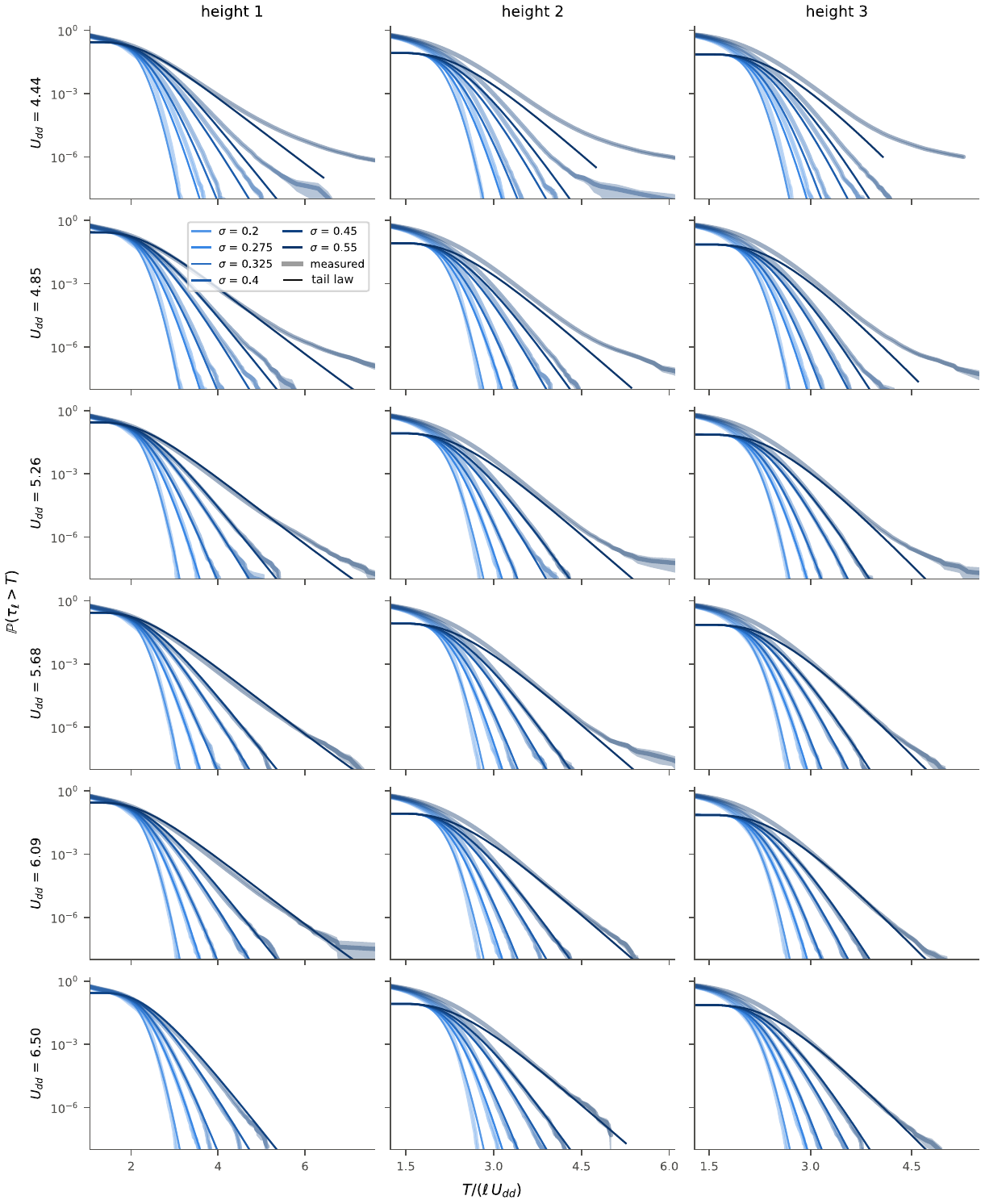}
    \caption{\textbf{Fit of the tail law to simulated multiplier pipeline stage data.} The predictions of our fit tail law vs exact results obtained via monte-carlo simulation. A single value of $\pi_{\ell}$ is fit for each $h$. We obtained $\pi_{\ell} \approx (0.28, 0.085, 0.074)$ for $h=(1, 2, 3)$.The tail law is an excellent model of the data for large values of $U_{dd}$ and small values of $\sigma$. The law breaks down for small $U_{dd}$ due to the numerous $1/U_{dd}$ expansions used in it's derivation. Misfit is worsened as $\sigma$ is increased, due to the increased influence of unmodeled near-static failures.}
    \label{fig:multiplier_tail_fit}
\end{figure}

\begin{figure}
    \centering
    \includegraphics[width=\linewidth]{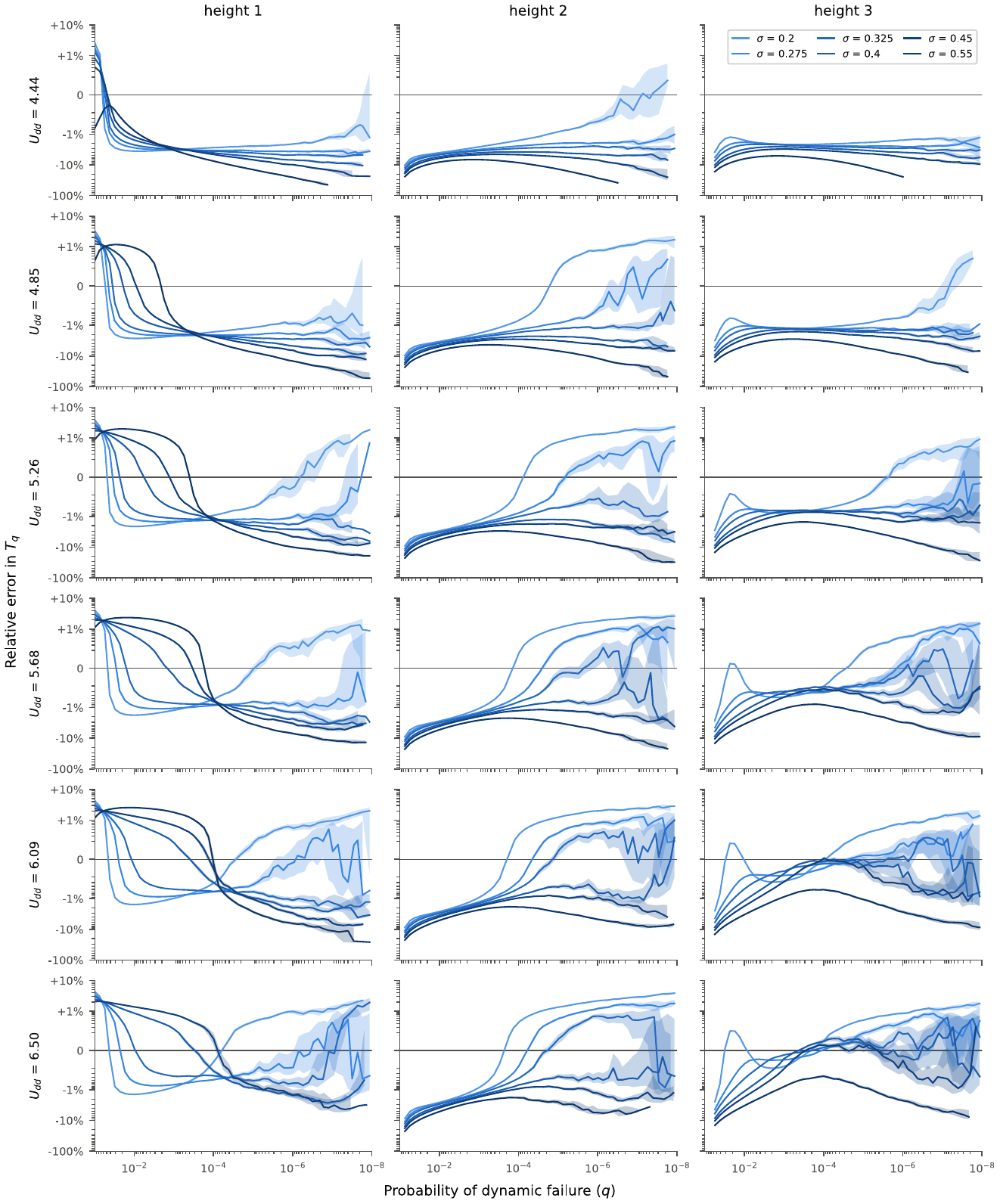}
    \caption{\textbf{Errors in the tail law's delay predictions for the multiplier pipeline stage.} The relative error in our model's prediction of $T_q$. This plot was generated using the same data as Fig.~\ref{fig:multiplier_tail_fit}.}
    \label{fig:mult_tail_error}
\end{figure}

Fig.~\ref{fig:multiplier_tail_fit} compares the tail law (main text Eqs.~\ref{eq:tail_dist} and~\ref{eq:uncond}) to our monte-carlo simulations of the multiplier pipeline stage, and Fig.~\ref{fig:mult_tail_error} shows the corresponding errors in the predicted clock period. $\pi_{\ell}$ was fit separately for each pipeline depth $h$ (see Methods). For most operating points, the tail law predicts the clock period required to achieve a given $p_{\text{dyn}}$ to within a few percent. The largest errors occur at low $U_{dd}$ and large $\sigma$, where near-static failures (see main text) make the deep tail heavier than Eq.~\ref{eq:uncond} predicts.

\begin{figure}
    \centering
    \includegraphics[width=\linewidth]{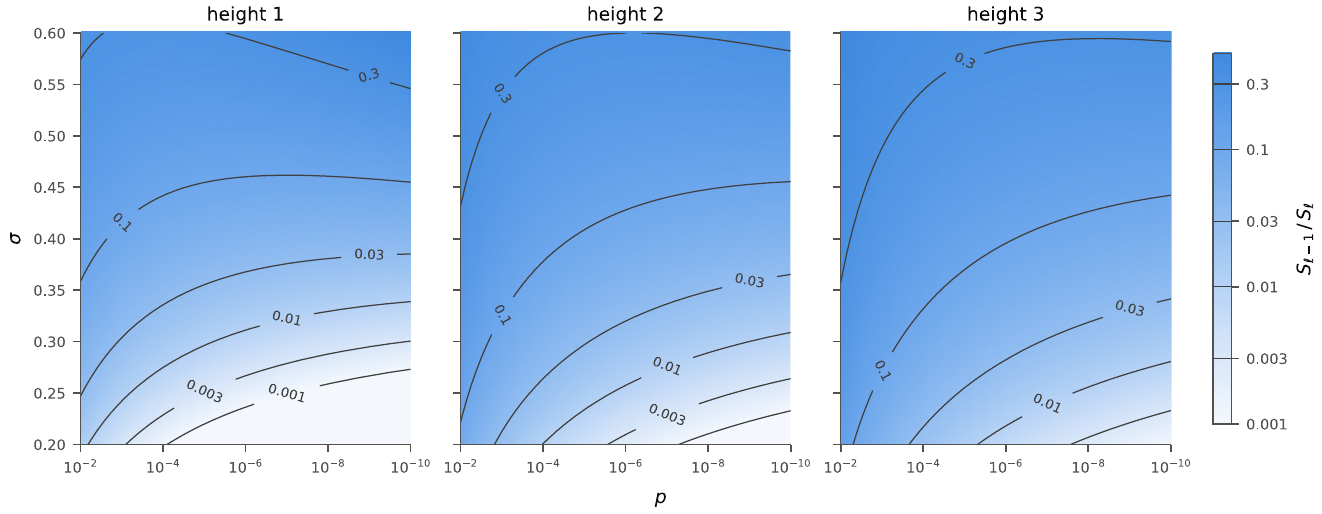}
    \caption{\textbf{The relative magnitude of the next order of the tail law.} As $\sigma$ increases, neglecting the contribution of critical paths of length $\ell - 1$ becomes a poorer and poorer approximation.}
    \label{fig:tail_next_order}
\end{figure}

The accuracy of the tail law relies on the shorter chains being negligible in the tail. Fig.~\ref{fig:tail_next_order} shows the size of the first neglected term, $S_{\ell - 1}/S_{\ell}$, evaluated at the clock period required to achieve a given $p$. For small values of $\sigma$, this term is negligible, while for large $\sigma$ it grows to be a significant fraction of the leading term. This is the origin of the upper bound on $\sigma$ discussed in the main text: as process variations grow stronger, shorter chains become increasingly likely to be as slow as the longest one.

\subsection{Wide circuits}\label{sec:sm_wide}

In a wide circuit, a given set of inputs may set more than one ($N_{\ell}$) chains of length $\ell$ in motion at once. Following the same reasoning as for thin circuits, in the tail the circuit misses timing if any one of these $N_{\ell}$ chains is slower than the clock period. Treating the chains as independent, the probability that none of them are slower than $T$ is $F_{\ell}^{N_{\ell}}$. In the tail $1 - F_{\ell}$ is small, and we may expand,
\begin{equation}
    F_{\ell}^{N_{\ell}}(T) \approx 1 - N_{\ell} \left( 1 - F_{\ell}(T) \right)
\end{equation}
Averaging over inputs, we find,
\begin{equation}
    p_{\text{dyn}} \approx \mathbb{E}\left[ N_{\ell} \right] \left( 1 - F_{\ell}(T) \right)
\end{equation}
which is identical in form to Eqs.~\ref{eq:tail_dist} and~\ref{eq:uncond}, with $\pi_{\ell}$ now taking on the meaning of the expected number of length-$\ell$ chains set in motion by the inputs. Unlike in thin circuits, $\pi_{\ell}$ is not a probability, and may be larger than 1. This expansion is valid as long as $N_{\ell}(1 - F_{\ell}) \ll 1$, which is satisfied in the regime of small $p_{\text{dyn}}$ that we are interested in.

\begin{figure}
    \centering
    \includegraphics[width=\linewidth]{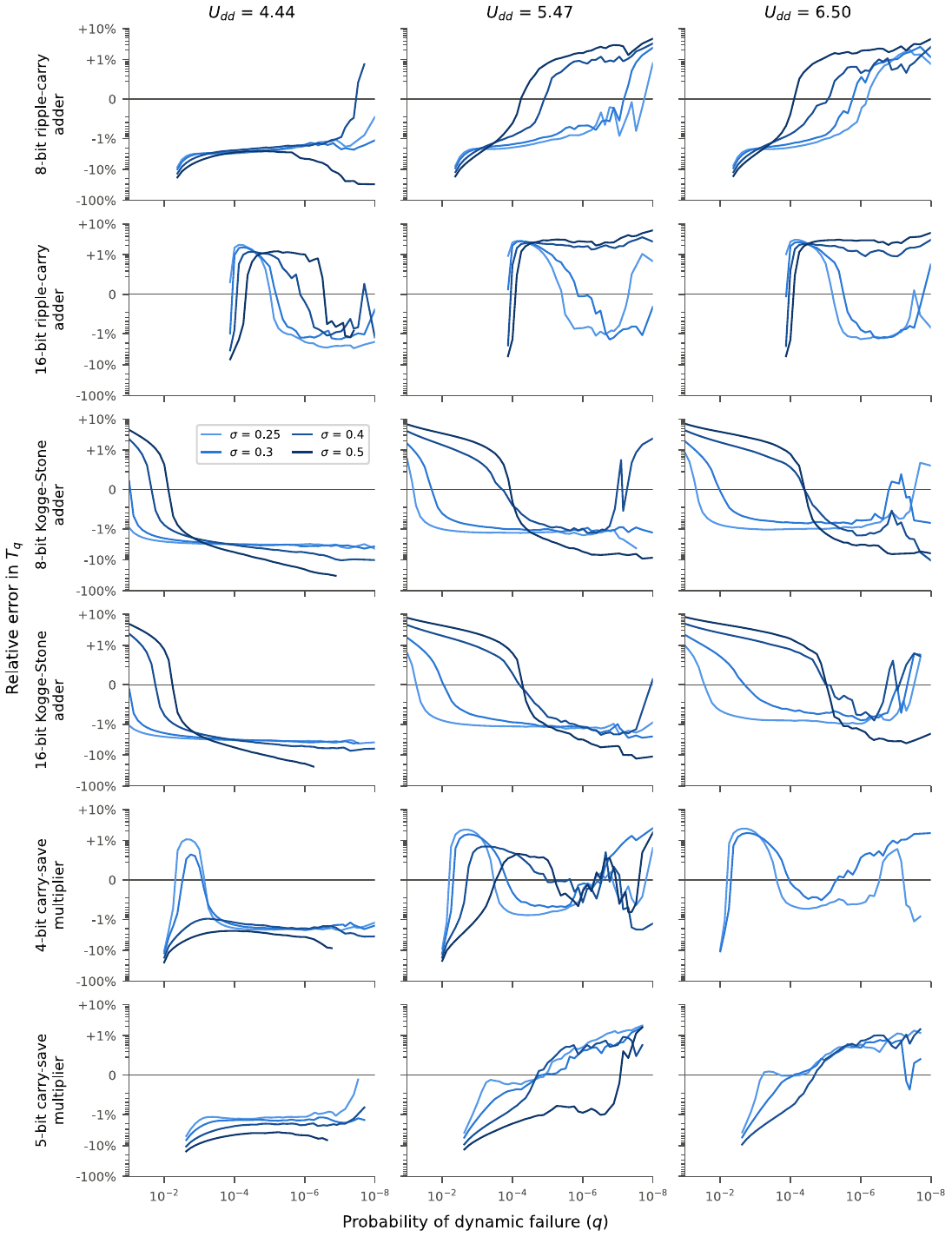}
    \caption{\textbf{Errors in the tail law's delay predictions for several other circuit topologies.} The relative error in $T_q$ for a few different circuit topologies. The ripple-carry adder and full carry-save multiplier are ``thin" topologies, as made evident by the obtained $\pi_{\ell}$ values: $(4.7 \times 10^{-3}, 1.7 \times 10^{-4} )$ and $(1.0 \times 10^{-2}, 3.1 \times 10^{-3})$ for the smaller and larger variants of each circuit, respectively. In contrast, the Kogge-stone adder is wide, featuring $\pi_{\ell} \approx (6.9, 29)$ for the smaller and larger circuits, respectively.}
    \label{fig:other_tail_error}
\end{figure}

To test whether the tail law applies to logic circuits more generally, we repeated our monte-carlo experiment on several circuits with different structures: 8- and 16-bit ripple-carry adders, 8- and 16-bit Kogge-Stone adders, and 4- and 5-bit carry-save array multipliers. The ripple-carry adders and multipliers are thin, while the Kogge-Stone adders are wide: their shallow prefix trees contain many paths of similar length. Fig~\ref{fig:other_tail_error} shows that the tail law describes all of these circuits about as well as it describes the multiplier pipeline stage.

\section{Optimal operating voltage and energy consumption}\label{sec:sm_energy}

\subsection{Energy consumption of a NOT gate}

An understanding of the energy consumption of logic gates, both during active state changes (switching) and during idle states (leaking), is central to the results presented in this work. To understand these dynamic and static contributions to total energy consumption, in this section, we will develop an approximate analytical formula that quantifies the static and dynamic contributions to the energy consumption of a NOT gate.

The energy consumed by a logic gate is given by integrating the power provided by the gate's supply over time.
\begin{equation}\label{eq:energy_int}
    E_g \left( t \right) = \int_0^{t} V_{dd} I(t') d t'
\end{equation}

An approximate solution to the integral ~\ref{eq:energy_int} for the NOT gate can be produced using the switching logistic ~\ref{eq:not_dyn} derived in Sec.~\ref{sec:inverter_delay}. We work in terms of the dimensionless energy,
\begin{equation}\label{eq:not_energy_int}
\mathcal{E}_g \left( \tau\right) = \frac{E_g \left( \tau \right)}{C V_T^2}
\end{equation}
For the inverter, current leaves the supply through a single PMOS transistor, so we can write,
\begin{equation}\label{eq:dimless_energy_int}
    \mathcal{E}_g \left( \tau \right) = \frac{\alpha_p U_{dd}}{x} \int_0^{\tau}  \left( 1 - \frac{y}{d} \right) d \tau'
\end{equation}

In the case that the input is low, we can use Eq.~\ref{eq:logistic_growth} to develop an approximate closed-form for Eq.~\ref{eq:dimless_energy_int}. We aren't interested in the time-dependence of energy while the gate is still switching, so we assume,
\begin{equation}\label{eq:long_time}
    e^{r_0 \tau} \gg d
\end{equation}
for which we find,
\begin{equation}
     \int_0^{\tau} \frac{y_0}{d} d \tau' \approx \frac{K_0}{r_0} \left( -U_{dd} - \log{K_0} \right) + K_0 \tau
\end{equation}
substituting this result into Eq.~\ref{eq:dimless_energy_int} and simplifying, we find,
\begin{equation}\label{eq:not_charging_approx}
    \mathcal{E}_g \approx U_{dd}^2 + x\, U_{dd}\, e^{-U_{dd}}\, \left( \frac{I_n}{I_0}\right) \left( \frac{e^{U_{dd}} I_0 t}{C V_T} \right)
\end{equation}
where the coefficient on each term has been taken to leading order in $\frac{1}{d}$, and we have used the definition of $\tau$ to write the result in terms of physical time $t$, measured in units of the switching time $C V_T / (I_0 e^{U_{dd}})$ set by some arbitrary current scale $I_0$.

\begin{figure}
    \centering
    \includegraphics[width=0.8\linewidth]{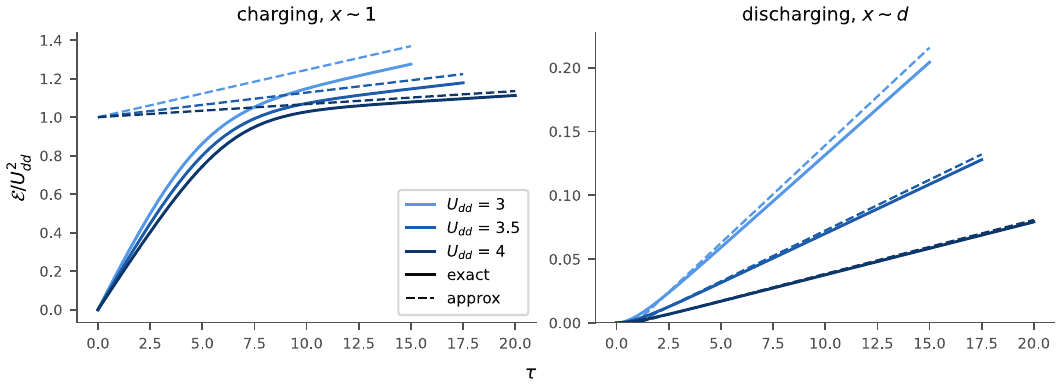}
    \caption{\textbf{The energy consumption of the NOT gate during switching} Comparing exact numerical evaluations of Eq.~\ref{eq:not_energy_int} and to the approximate expressions developed in this section.}
    \label{fig:not_energy}
\end{figure}

The two terms in Eq.~\ref{eq:not_charging_approx} separately account for the contributions of dynamic and static sources of power consumption to the total energy budget (Fig.~\ref{fig:not_energy}). The first term, which scales with $U_{dd}^2$, accounts for all of the energy associated with the switching of the gate from 0 to 1 (charging the capacitance, shoot-through currents, etc). The second term, which grows linearly with the time the gate is powered on, accounts for the contributions of leakage through the nominally off NMOS device. As we can see, leakage contributions are suppressed exponentially as $U_{dd}$ is increased.

By a similar analysis using Eq.~\ref{eq:approx_high}, we find for the discharging case, in which the supply only feeds leakage through the nominally off PMOS device,
\begin{equation}\label{eq:not_discharging_approx}
    \mathcal{E}_g \approx \frac{d}{x}\, U_{dd}\, e^{-U_{dd}} \left( \frac{I_p}{I_0}\right) \left( \frac{e^{U_{dd}} I_0 t}{C V_T} \right)
\end{equation}

\subsection{Energy consumption in CMOS circuits}

The energy consumption characteristics of other gates (like NAND) are similar to Eq.~\ref{eq:not_charging_approx} with modified constants. For example, the NAND gate has to charge up its intermediate node in addition to its output, and so its dynamic power consumption should depend on the parameter $\gamma$. Additionally, the leakage paths through a NAND gate are different than a NOT gate, possibly involving multiple transistors arranged in parallel or series.

This reasoning motives the following functional form for $\mathcal{E}$, the total (dimensionless) energy consumption of a CMOS circuit made up of NAND gates,
\begin{equation}\label{eq:circuit_energy}
    \mathcal{E} = \mathcal{E}_{\text{chg}} + \mathcal{E}_{\text{leak}}
\end{equation}

The charging term is,
\begin{equation}
    \mathcal{E}_{\text{chg}} = A U_{dd}^2
\end{equation}
$A$ is the sum of the charging coefficients for each gate in the circuit. Since $\mathcal{E}$ is a dimensionless energy, $A$ is roughly an order one constant times the number of capacitance $C$ charged during the operation of the logic block.

Considering that a large circuit will have many different leakage paths through a combination of NMOS and PMOS devices, for the leakage term it is reasonable to write,
\begin{equation}
    \mathcal{E}_{\text{leak}} = T U_{dd} e^{-U_{dd}} \left( \sum_{k \in \mathcal{N}_n} \frac{I_n^k}{I_{0}} + \sum_{k \in \mathcal{N}_p} \frac{I_p^k}{I_{0}} \right)
\end{equation}
where $\mathcal{N}_n$ and $\mathcal{N}_p$ are the sets of NMOS and PMOS leakage paths, and $T$ is the time the circuit spends leaking per operation (the clock period), in the rescaled time defined in Eq.~\ref{eq:nand_dimless_time}. Replacing the sums with averages over the current parameters (over the process variation distribution ~\ref{eq:pv_def}), we can find,
\begin{equation}\label{eq:leakage_energy}
    \mathcal{E}_{\text{leak}} = B U_{dd} e^{-U_{dd}} e^{\frac{\sigma^2}{2}} T
\end{equation}
\begin{equation}
    B = \left( N_n + N_p \right) e^{\frac{\mu_n + \mu_p}{2}} b
\end{equation}
where $N_n$ and $N_p$ are the average number of NMOS and PMOS leakage paths in the circuit (respectively), and $b$ quantifies how leakage current is balanced between the two device polarities,
\begin{equation}
    b = \cos{\phi}^2 e^{\frac{\mu}{2}} + \sin{\phi}^2 e^{\frac{-\mu}{2}}
\end{equation}
\begin{equation}
    \cos{\phi}^2 = \frac{N_n}{N_n + N_p}
\end{equation}

\subsection{Energy-Reliability Tradeoffs}\label{sec:sm_e_tradeoff}

Taken together with the work done on static failure in our previous paper, the theory presented in this appendix allows for the energy-reliability tradeoffs in low-voltage CMOS logic to be quantified precisely. Eq.~\ref{eq:failure_factor} states how overall circuit failure is split into static and dynamic components $p_{stat}$ and $p_{dyn}$. The power law discovered in our previous paper tells us how $p_{stat}$ varies with $U_{dd}$ and $\sigma$, and therefore how much of our failure budget remains for $p_{dyn}$ at any particular operating point. Eq.~\ref{eq:tq_approx} predicts how much time we must allow a particular logic circuit to run (the computer's clock period) for to achieve a particular $p_{dyn}$. Eq.~\ref{eq:circuit_energy} tells us how a circuit's energy consumption scales with clock period and operating point.

This large system of equations implicitly specifies an optimization problem that can be solved to determine $U^*$, the operating voltage that minimizes the total energy consumption of a logic block given some desired overall failure rate $p$ and process variation strength $\sigma$,
\begin{equation}\label{eq:u_star}
    U^* \left[ p, \sigma \right] = \argmin_{U_{dd}} \mathcal{E}\left[ p, \sigma, U_{dd} \right]
\end{equation}
\begin{equation}
    \mathcal{E}^* \left[ p, \sigma \right] = \mathcal{E}\left[ p, \sigma, U^* \right]
\end{equation}

In this section, we will demonstrate that Eq.~\ref{eq:u_star} can be approximately solved in the regime that is relevant to throughput-optimized arithmetic circuits. For practically relevant values of $p$ and $\sigma$, at $U^*$, circuit failures turn out to be dominantly dynamic,
\begin{equation}\label{eq:dyn_dom}
    p \approx p_{dyn}
\end{equation}

In this case, we can substitute Eq.~\ref{eq:tq_approx} into the expression for leakage energy (Eq.~\ref{eq:leakage_energy}) to produce a single equation that explicitly connects $\mathcal{E}$, $U_{dd}$, $p$, and $\sigma$,
\begin{equation}\label{eq:e_vs_p}
    \mathcal{E} = A\,\Udd^2\left(1 + e^{U_0 + U_\Delta - \Udd}\right) - B\,e^{\sigma^2/2}\, \ell \,r\,\Udd\,e^{-\Udd}
\end{equation}
where we've defined the voltage scales,
\begin{equation}
    U_0 = \ln\frac{\ell \,m\,b}{\rho}
\end{equation}
\begin{equation}
    U_\Delta = \sigma^2 + \ln(1 + \xi)
\end{equation}
$\rho$ measures the number of charging events relative to the number of leaking transistors,
\begin{equation}
    \rho = \frac{A}{N_n + N_p}
\end{equation}
and $\xi$ measures the excess slack added to the clock period beyond $m_{\ell}$ (Eq.~\ref{eq:tq_approx}),
\begin{equation}
    \xi = \frac{\sqrt{s_{in}^2 + \epsilon_\sigma s_{pv}^2}}{m\sqrt{\ell}} z_q \left[1 + \eta_\ell\left(z_q - \frac{1}{z_q}\right)\right]
\end{equation}
\begin{equation}
    z_q = \Phi^{-1} \left( 1 - \frac{p}{\pi_{\ell}}\right)
\end{equation}
where $\Phi$ is the standard normal CDF as usual.

\begin{figure}
    \centering
    \includegraphics[width=\linewidth]{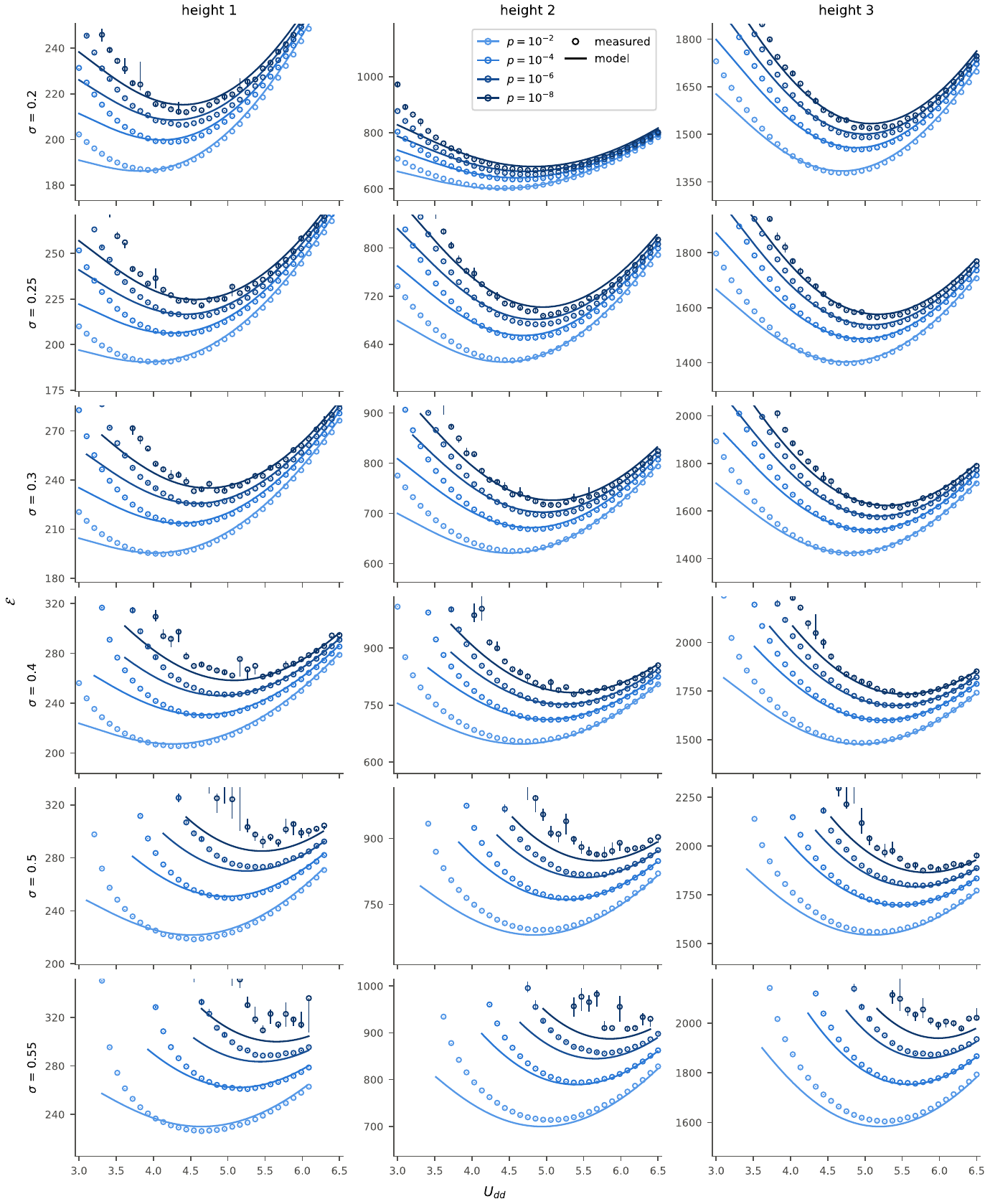}
    \caption{\textbf{Fit of the energy model to simulation data.} Fitting Eq.~\ref{eq:e_vs_p} to results obtained via exact monte-carlo simulation. Each value of $h$ was fit independently, yielding $\rho / b = (0.27, 0.30, 0.33)$ for $h=(1, 2, 3)$. }
    \label{fig:energy_fit}
\end{figure}

Fig.~\ref{fig:energy_fit} shows a fit of Eq.~\ref{eq:e_vs_p} to results obtained via monte-carlo simulation. Agreement is good in the regime in which the tail-law for timing (Eq.~\ref{eq:tq_approx}) holds.

To make progress on minimizing Eq.~\ref{eq:e_vs_p}, we will first drop the sub-leading term in $U_{dd}$, which accounts for the remainder term of the delay distribution,
\begin{equation}\label{eq:e_simple}
    \mathcal{E} \simeq A\,\Udd^2\left(1 + e^{U_0 + U_\Delta - \Udd}\right)
\end{equation}

$U^*$ can be identified by differentiating Eq.~\ref{eq:e_simple} with respect to $U_{dd}$ and solving for the zero. This yields,
\begin{equation}\label{eq:e_no_r}
    f = \frac{2}{U^* - 2}
\end{equation}
\begin{equation}
    f \equiv e^{U_0 + U_{\Delta} - U^*}
\end{equation}

The exact solution to Eq.~\ref{eq:e_no_r} is known in terms of the lower branch of the Lambert W function,
\begin{equation}\label{eq:lamb_w}
    U^* = 2 - W_{-1}\!\left(-2\,e^{2 - U_0 - U_\Delta}\right)
\end{equation}
While Eq.~\ref{eq:lamb_w} is exact, it does not lead to a simple relation that connects $\mathcal{E}^*$ to $\sigma$ and $p$.

To develop a simpler approximate form for $\mathcal{E}^*$, we first note that $\ln{f}$ is a small parameter in the sub-digital voltage regime that we are interested in here. As shown in our previous work on static failure, if Eq.~\ref{eq:dyn_dom} is to hold, then $U_{dd} \gtrsim 4$ for practically relevant values of $\sigma$ and $p$. However, to minimize energy consumption, we will keep $\ell$ small enough such that $U^*$ does not exceed this "static failure" threshold by too large a margin (i.e we wont be considering $U_{dd}$ values much larger than say 6 or 7). Therefore, for sub-digital logic, it is reasonable to expand $\mathcal{E}$ about $U^*$,
\begin{equation}\label{eq:e_star_expansion}
    \mathcal{E} \rvert_{U_{dd} =U_0 + U_\Delta }= \mathcal{E}^* + \frac{d \mathcal{E}}{d U_{dd}} \rvert_{U_{dd} = U^*}\,\ln f + \frac{1}{2}\,\frac{d^2 \mathcal{E}}{d U_{dd}^2} \rvert_{U_{dd} = U^*}\,\ln^2 f + \cdots
\end{equation}

Because $U^*$ optimizes $\mathcal{E}$,
\begin{equation}
    \frac{d \mathcal{E}}{d U_{dd}} \rvert_{U_{dd} = U^*} =0
\end{equation}

\begin{figure}
    \centering
    \includegraphics[width=0.5\linewidth]{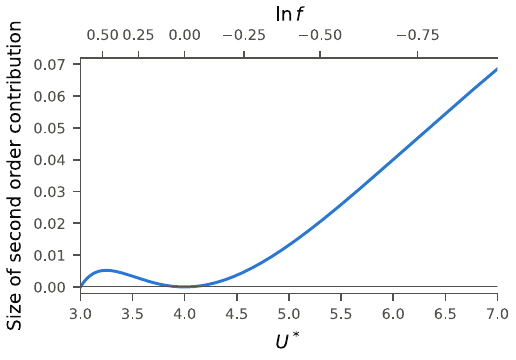}
    \caption{\textbf{Impact of the second order correction on $\mathcal{E}^*$.} Eq.~\ref{eq:e_star_approx} is a good model for the actual behavior of $E^*$ when $U^*$ isn't too large. }
    \label{fig:e_second_order}
\end{figure}

\begin{figure}
    \centering
    \includegraphics[width=\linewidth]{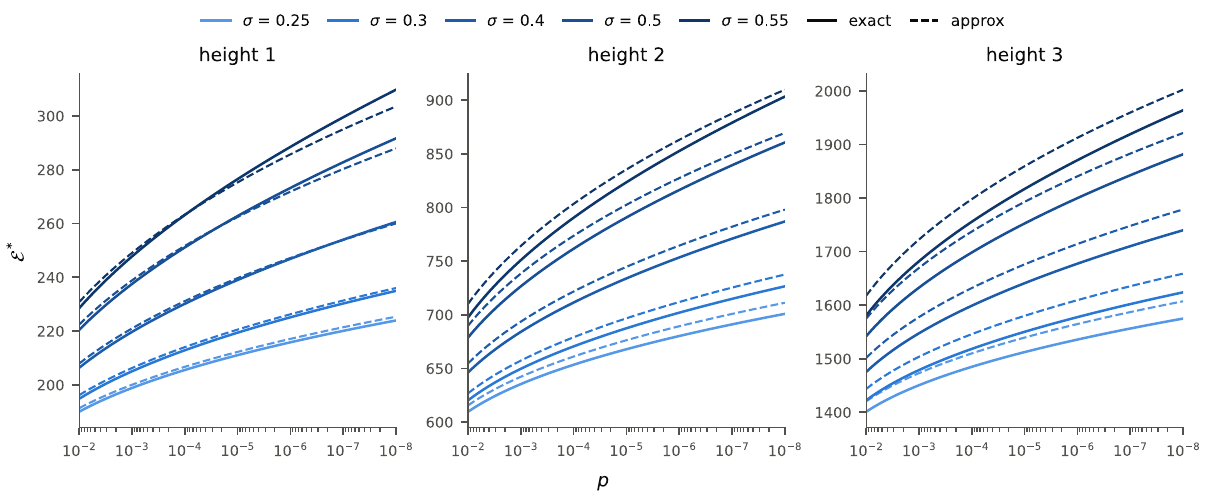}
    \caption{\textbf{Approximate vs exact minimization of $\mathcal{E}$.} Eq.~\ref{eq:e_star_approx} compared to exact solutions for $E^*$ obtained via monte-carlo simulation. Agreement worsens as $h$ increases due to an increasing contribution of the higher order terms in Eq.~\ref{eq:e_star_expansion}.}
    \label{fig:e_approx}
\end{figure}

So, to second order in $\ln{f}$, we are left with,
\begin{equation}
    \mathcal{E}\rvert_{U_{dd} =U_0 + U_\Delta } \simeq \mathcal{E}^*\left[1 + \frac{U^* - 3}{U^{*2}}\,\ln^2\!\left(\frac{2}{U^* - 2}\right)\right]
\end{equation}
the second term in the brackets is much smaller than 1 for the voltages of interest here (see Fig.~\ref{fig:e_second_order}). Therefore, we can drop it, which leaves us with,
\begin{equation}\label{eq:e_star_approx}
    \frac{\mathcal{E}^*}{2 A U_0^2} \approx \left( 1 + \frac{U_{\Delta}}{U_0}\right)^2
\end{equation}
As shown in Fig.~\ref{fig:e_approx}, Eq.~\ref{eq:e_star_approx} is a good model for the optimal operating point of the multiplier pipeline stage.

A slightly simpler form for $U_0$ can be found by making a few more controlled approximations. Within the $\sigma$ range of interest,
\begin{equation}
    \epsilon_{\sigma} \approx \sigma^2
\end{equation}
and deep in the tail of the delay distribution,
\begin{equation}
    z_q - \frac{1}{z_q} \approx z_q
\end{equation}

This leaves us with,
\begin{equation}\label{eq:u_delta}
    U_\Delta \approx \sigma^2 + \ln\!\left[1 + \frac{s_{pv}}{m}\sqrt{\sigma^2 + \sigma_{in}^2}\;\frac{z_q}{\sqrt{\ell}}\left(1 + \frac{\eta}{\sqrt{\ell}}\, z_q\right)\right]
\end{equation}
where we've defined the effective variation induced by the input distribution,
\begin{equation}
    \sigma_{in} = \frac{s_{in}}{s_{pv}}
\end{equation}

\begin{figure}
    \centering
    \includegraphics[width=\linewidth]{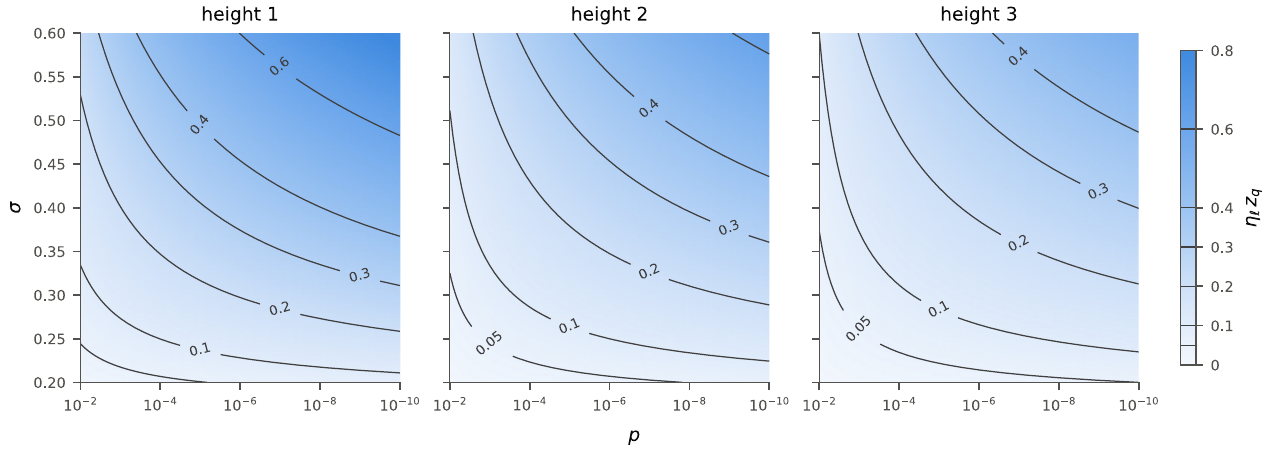}
    \caption{\textbf{Importance of the skew term to $U_{\Delta}$.} As $\sigma$ increases and $p$ decreases, the second-order term in Eq.~\ref{eq:u_delta} becomes increasingly important.}
    \label{fig:skew_import}
\end{figure}

The scaling of $U_{\Delta}$ with $z_q$ depends on the magnitude of $z_q$. For smaller values of $z_q$, where $\frac{\eta}{\sqrt{\ell}} z_q \ll 1$, the linear term in Eq.~\ref{eq:u_delta} dominates. As $z_q$ increases, the quadratic one begins to take over. Fig.~\ref{fig:skew_import} shows how these two terms compete for our multiplier pipeline stages.

